\documentclass[acmsmall,screen,nonacm]{acmart}
\usepackage{wrapfig}
\usepackage{adjustbox}
\newlength{\benchmarktablewidth}
\setcopyright{none}
\usepackage{amsmath}

\usepackage{colortbl}
\usepackage{multirow}
\usepackage{xcolor}
\usepackage{listings}
\usepackage[ruled,vlined,linesnumbered]{algorithm2e}
\DontPrintSemicolon
\usepackage{tikz}
\usepackage{listings}
\usepackage{threeparttable}
\usepackage{xcolor}
\usepackage[most]{tcolorbox}
\definecolor{promptgray}{RGB}{65,65,65}
\definecolor{codebg}{rgb}{0.95,0.95,0.95}
\newcommand{\opname}[1]{\texttt{#1}}
\usepackage{subcaption}
\usepackage{caption}
\usepackage{capt-of}
\usepackage{hyperref}
\usepackage{array}

\renewcommand\footnotetextcopyrightpermission[1]{}
\authorsaddresses{}

\begin{document}

\title{ DeFusion: Decompiling Large Neural Networks from Optimized x86 Binaries}

\author{Lianjing Wang}
\affiliation{%
  \institution{Hunan University}
  \country{China}
}
\author{Rufeng Liu}
\affiliation{%
  \institution{Hunan University}
  \country{China}
}
\author{Yufeng Zhang}
\affiliation{%
  \institution{Hunan University}
  \country{China}
}
\author{Kenli Li}
\affiliation{%
  \institution{College of Information Science and Engineering, National Supercomputing Center in Changsha, Hunan University}
  \country{China}
}
\author{Zhenbang Chen}
\affiliation{%
  \institution{College of Computer, National University of Defense Technology}
  \country{China}
}
\author{Ji Wang}
\affiliation{%
  \institution{National University of Defense Technology}
  \country{China}
}

\begin{abstract}
Deployed neural networks are often distributed solely as optimized, stripped binaries. Compilation obscures high-level model information, including operator types, computation graph topology, tensor shapes, operator attributes, and model parameters. Recovering this information is essential for white-box security analysis of deployed neural networks. However, existing neural-network binary decompilation methods primarily target conventional convolutional neural networks (CNNs) and cannot handle large-scale neural networks such as Transformers and large language models (LLMs). The primary challenges arise from complex operator fusion introduced by modern AI compilers.

In this work, we present DeFusion, the first decompilation framework capable of decompiling LLMs from optimized x86 binaries. DeFusion combines the semantic reasoning capabilities of LLMs with precise static and dynamic program analysis to recover primitive operators within fused operators, their topology, attributes, and tensor shapes, model parameters, and the overall computation graph. We evaluate DeFusion on 18 neural networks spanning CNNs, Transformers, and LLMs, including models with more than seven billion parameters. DeFusion successfully decompiles all 18 models end to end and recovers complex fused operators containing up to eleven primitive operators. These results demonstrate that DeFusion extends neural-network binary decompilation beyond conventional CNNs to Transformers and LLMs.
\end{abstract}

\maketitle

\section{Introduction}

Neural networks are widely deployed in binary form on end devices and edge-computing platforms. Modern AI compilers compile and optimize neural networks for target platforms such as x86~\cite{tvm2018,rotem2018glow}. The resulting binaries do not preserve the original computation graph.
This binary-only setting limits security analysis and hinders the localization of backdoors and model tampering. Recovering model structure and computation
semantics from binaries enables white-box analysis of data flows, parameters,
and internal behavior~\cite{chao2023jailbreaking,deng2024masterkey,pryzant2023automatic,autodan,refusal,wei2024assessing}.

Reconstructing the computation graph requires recovering operator types and attributes, tensor shapes, parameters, and model topology.
AI compilers lower operators into low-level computational instructions and memory accesses within kernel functions, leaving the original computation graph topology implicit in tensor read-write dependencies. Model parameters are stored as constants in the data section. Traditional decompilers can only recover C-like pseudocode and cannot directly reconstruct the model computation graph.

Existing DNN decompiling methods~\cite{btd,neuroscope,dnd,neurodex} primarily target traditional small CNN binaries. These methods are typically based on the following assumption: \textit{each kernel function implements a single primitive operator or a simple, fixed fusion pattern (e.g., convolution, addition, and ReLU)}.
Accordingly, they treat kernel functions as the boundaries for basic operator analysis.
They infer the operator type and attributes from the loop structure, memory-access ranges, and inputs and outputs of the entire kernel. They then infer model topology from inter-kernel dataflow, extract parameters from the binary, and finally reconstruct the entire computation graph.

However, large-scale neural networks, including Transformers and LLMs, have hundreds of operator instances and more complex topology than traditional CNNs.
These features pose two challenges for existing DNN decompilation methods.
First, \textit{existing methods fail to recover operator types and topology that are obscured by operator fusion}.
AI compilers~\cite{tvm2018,tensorrt} typically use aggressive optimizations to fuse multiple operators into a single kernel function and interleave their loops and memory accesses, thereby improving inference performance.
For example, a binary compiled from GPT-Neo-125M contains a fused operator comprising 10 primitive operators.
Kernel boundaries no longer coincide with operator boundaries, and intermediate tensors are no longer exposed as kernel-function parameters.  Consequently, existing methods cannot reliably identify internal operator instances and their types, let alone reconstruct the computational-graph topology.

Second, \textit{Transformer and LLM binaries involve more complex tensor-shape and memory-layout transformations and use a wider range of operator attributes. Such operator metadata is difficult for existing methods to recover}. Operator fusion further obscures intermediate tensors and their associated shape transformations. Specifically, dimensions such as batch size and sequence length appear as symbolic variables in binary address calculations and are determined only at runtime. Because existing methods typically rely on static loop bounds and fixed address offsets, they struggle to recover these symbolic shapes.


To address these two challenges, we present DeFusion, the first neural-network binary decompilation framework that supports optimized x86 binaries compiled from large-scale models, including Transformers and LLMs. 
To decompile complex fused operators, DeFusion first decompiles each fused kernel into C-like pseudocode and then uses an LLM to identify primitive operator instances within each kernel and infer their metadata, including attributes, operand roles, and tensor shapes.
Since decompiling certain operators requires runtime information, DeFusion performs dynamic binary analysis to collect the necessary information, thereby complementing the results of LLM reasoning.
To recover the network topology, DeFusion performs def-use analysis on the pseudocode to identify data dependencies among primitive operators within each fused kernel. It then uses dynamic binary analysis to recover inter-kernel data dependencies and infer the topology connecting the fused operators.

Since LLMs may produce incorrect results, DeFusion introduces a feedback-guided refinement loop. Following initial decompilation, DeFusion reconstructs a computation graph for each fused operator and compares its outputs with those of the corresponding original kernel using identical inputs. If the outputs differ, DeFusion collects runtime information and uses it to guide the LLM in refining the recovered result. The refinement loop continues until the result passes validation. Overall, DeFusion combines semantic inference, static and dynamic program analysis, dynamic validation, and feedback-guided refinement and succeeds in decompiling large-scale neural network binaries with complex operator fusion patterns.

We evaluate DeFusion on a benchmark comprising 18 neural networks spanning CNNs, Transformers, and LLMs.
The largest model in the benchmark, Qwen2-7B, is an LLM with 7.6 billion parameters, 6,962 operator instances, and 8,460 data-flow edges.
DeFusion successfully decompiles all 18 models and reconstructs their computation graphs in the platform-independent ONNX format~\cite{onnx}.
We then compare the outputs of the decompiled ONNX model and the original binary on a public validation set. The model passes validation if all outputs match or any differences arise solely from accumulated floating-point computation errors. This end-to-end validation further supports the functional correctness of the decompilation results.


\paragraph{Contributions.} The contributions of this paper are as follows.
\begin{itemize}
\item We develop a decompilation method that combines LLM-based semantic inference, static and dynamic program analysis, and runtime-guided refinement to recover operator types and attributes, tensor shapes, parameters, and model topology from complex fused operators. Our method is the first to support the decompilation of Transformer and LLM binaries.

\item We present DeFusion, the first neural-network binary decompilation system to support Transformer and LLM binaries compiled for x86 platforms.

\item We evaluate DeFusion on 18 neural networks spanning CNNs, Transformers, and LLMs and show that it successfully decompiles all 18 models.
\end{itemize}

\section{Background and Motivation}
\label{sec:motivation}

\subsection{Background}

\textbf{Security of Large Models and White-Box Analysis.}
Large language models (LLMs) are increasingly deployed on local devices, in private clouds, and in edge systems. As LLM deployment expands, model security has become increasingly important. 
Security threats and attacks against LLMs can be broadly categorized into black-box and white-box attacks ~\cite{chao2023jailbreaking,deng2024masterkey,pryzant2023automatic}.
Black-box attacks are conducted without access to model parameters, gradients, or other internal information. Attackers interact with a model solely through its inputs and outputs, attempting to bypass safety mechanisms through adversarially crafted prompts. In contrast, white-box attacks assume access to the model topology, weights, and gradients. Attackers can exploit this internal information to conduct jailbreak attacks or tamper with model behavior~\cite{autodan,refusal,wei2024assessing}, enabling capabilities that are difficult to achieve in black-box settings.

\textbf{Neural Network Binary Decompilation.}
Deployed LLMs are often distributed as stripped binaries in which the original
model representations and computational graphs are unavailable. Recovering
this information would enable comprehensive white-box security analysis.
In practice, neural network models are first represented in high-level formats such as ONNX~\cite{onnx}. 
AI compilers such as TVM~\cite{tvm2018} and TensorRT~\cite{tensorrt} lower high-level operators into low-level computational instructions and memory accesses within kernel functions, leaving the original computation graph topology implicit in tensor read-write dependencies. Model parameters are stored as constants in the data section.
 Existing studies, including BTD~\cite{btd}, DnD~\cite{dnd}, NeuroScope~\cite{neuroscope}, and NeuroDeX~\cite{neurodex}, recover operator types, attributes, and model topology from conventional convolutional neural networks and small language models. However, they cannot handle large models such as Transformers and LLMs.

\textbf{Operator Fusion.}
Modern AI compilers often apply aggressive graph-level optimizations, leading to extensive operator fusion in compiled neural network binaries.
Operator fusion allows downstream computations to directly consume intermediate results produced by preceding operators. By eliminating the need to allocate and materialize intermediate tensors in global memory, it reduces memory-allocation and memory-access overheads, while also decreasing function-call and kernel-launch overheads.

However, operator fusion does not follow fixed patterns. Fusion decisions depend on many factors, such as data dependencies, tensor shapes, and loop structures. Consequently, operators of the same type may fuse with different upstream or downstream operators. Subsequent compiler optimizations, such as loop unrolling and vectorization, further interleave computation and memory-access instructions from different operators. Thus, fused operators lack stable compositions and consistent code patterns, making their semantics difficult to recover directly from compiled binaries. Figure~\ref{fig:operator-fusion} illustrates kernel code fragments for fused and unfused operators.

\textbf{Decompilation of Transformers and LLMs.}
Compared with conventional CNNs, operator fusion in Transformers and LLMs is no longer restricted to a small set of fixed patterns. Existing tools such as DnD~\cite{dnd} and BTD~\cite{btd} both typically rely on pattern matching or learned classifiers over predefined operator sets, and thus struggle to recognize complex fused operators with unseen compositions or code patterns.

Moreover, Transformers and LLMs support dynamic batch sizes and variable-length inputs, causing certain tensor dimensions to be represented symbolically. Shape transformation operations, such as slicing and broadcasting, are also prevalent in fused operators. Consequently, existing methods~\cite{btd,neuroscope,dnd,neurodex} struggle to recover tensor shapes and operator attributes in LLMs.

To the best of our knowledge, no existing tool can decompile large-scale Transformers and LLMs at the time of writing.

\subsection{Motivation}

Table~\ref{tab:compare} summarizes key challenges in Transformer and LLM
binary decompilation and compares the capabilities of DNN binary decompilers.
Specifically, Transformer and LLM binary decompilation faces the following two major challenges.

\subsubsection{Challenge 1: Type and Topology Recovery From Complex Fused Operators}

\begin{figure*}[t]
    \centering

    \begin{minipage}[t]{0.59\textwidth}
        \vspace{0pt}
        \centering
        \captionsetup{type=figure}

        \begin{subfigure}[t]{\linewidth}
            \centering
            \includegraphics[width=\linewidth]{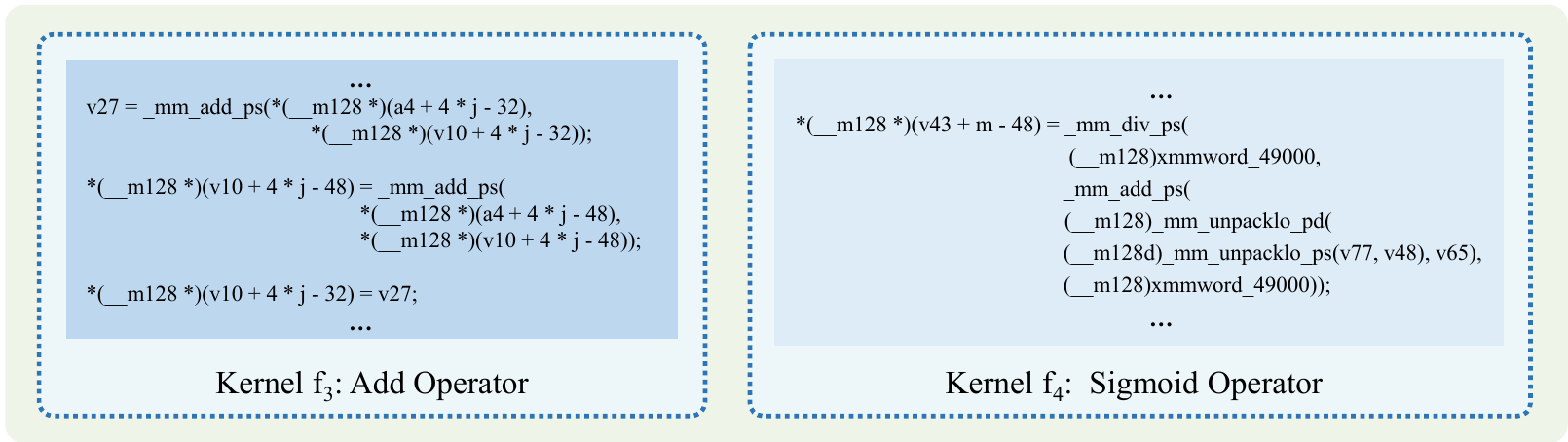}
            \caption{Code fragments from two separate kernels, $f_3$ and $f_4$.
            An Add operator and a Sigmoid operator are not fused and are
            compiled into separate kernels.}
            \label{fig:unfused}
        \end{subfigure}

        \vspace{0.6em}

        \begin{subfigure}[t]{\linewidth}
            \centering
            \includegraphics[width=\linewidth]{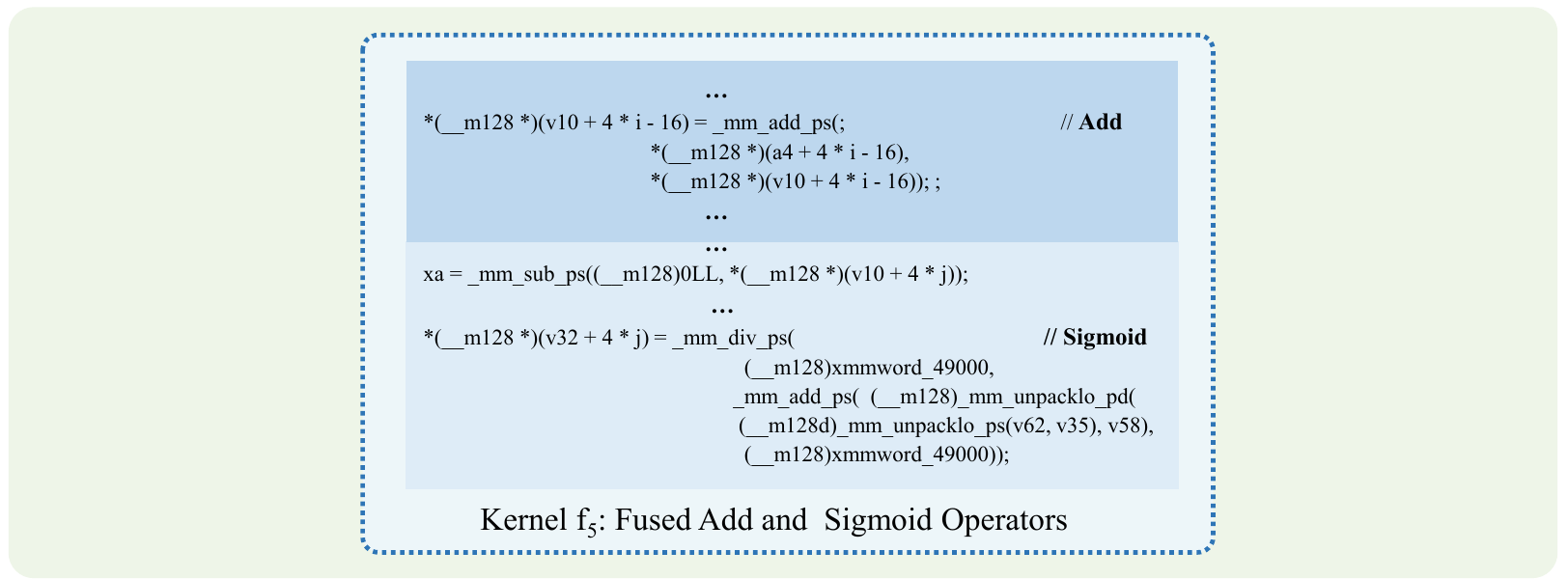}
            \caption{A code fragment from kernel $f_5$. An Add operator
            and a Sigmoid operator are fused and compiled into a single kernel.}
            \label{fig:fused}
        \end{subfigure}

        \caption{Code fragments of unfused and fused operators.}
        \label{fig:operator-fusion}
    \end{minipage}
    \hfill
    \begin{minipage}[t]{0.36\textwidth}
        \vspace{0pt}
        \centering
        \captionsetup{type=figure}

        \includegraphics[width=0.73\linewidth]{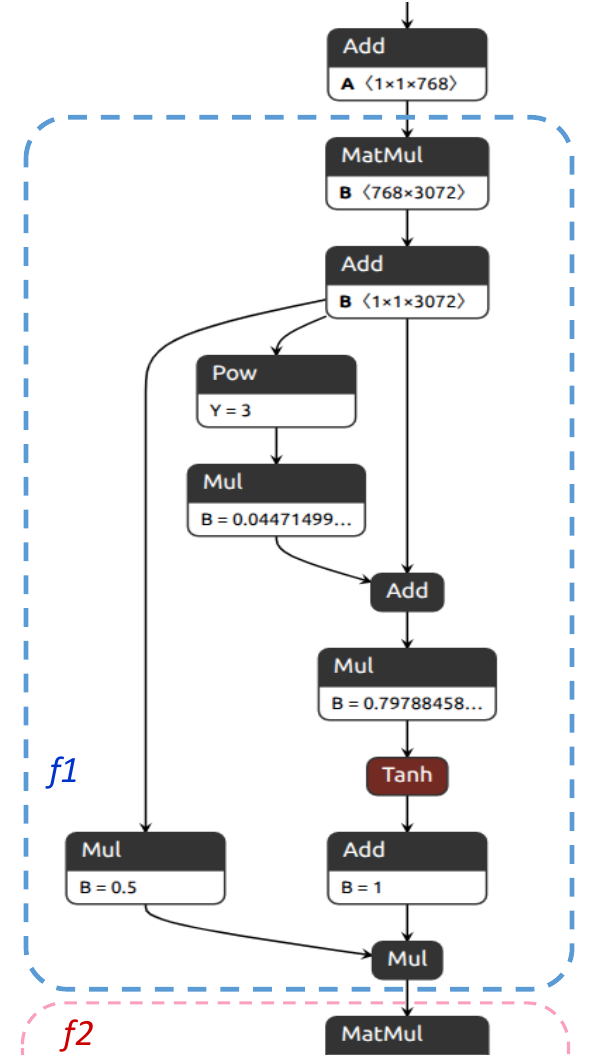}

        \caption{
        The blue dashed box highlights a fused operator from
        GPT-Neo-125M. It contains 10 primitive operators that are
        compiled into a single kernel ($f_1$) on the x86 platform.
        }
        \label{fig:exp}
    \end{minipage}

\end{figure*}

AI compilers typically lower individual operators or fused operators into one or more executable kernels.
In conventional CNNs, fusion patterns are generally limited to relatively regular, local operator combinations (e.g., Conv-Add-Activation).
When decompiling such networks, existing methods~\cite{btd,neuroscope,dnd} typically treat each kernel function as the boundary of a single operator or a fixed-pattern fused operator. They infer its type and metadata by analyzing the loop structures, memory-access patterns, and inputs and outputs of the entire kernel function. They then reconstruct the inter-operator topology according to data dependencies across kernels.

However, Transformers and LLMs exhibit substantially more diverse and complex fusion patterns. For example, a fused operator in GPT-Neo-125M contains 10 primitive operators connected by 11 data-dependency edges (Figure~\ref{fig:exp}), yet the entire fused region is compiled into a single kernel function. The intermediate results produced by these primitive operators are no longer exposed as independent kernel inputs or outputs. Moreover, compiler optimizations interleave computation and memory-access instructions originating from different primitive operators. Consequently, existing approaches that assume a one-to-one correspondence between an operator and a kernel function struggle to recover the primitive operator types and their internal data dependencies from fused operators. 
We analyze this challenge from two perspectives.
\begin{table}[t]
  \centering
  \scriptsize
  \setlength{\tabcolsep}{8pt}
  \renewcommand{\arraystretch}{1.1}

  \caption{Key challenges in Transformer and LLM binary decompilation
  and decompiler capabilities. N/S denotes unsupported. ``Limited''
  indicates limited support. See Table~\ref{tab:fusion-patterns} in the
  Appendix for a full list of operator fusion patterns supported by existing tools.}
  \label{tab:compare}

  \newcommand{\thead}[1]{\shortstack[c]{#1}}

  \begin{tabular}{@{}lccccc@{}}
    \toprule
    \thead{System}
    & \thead{Fused\\operators}
    & \thead{Topology inside\\fused operator}
    & \thead{Shape\\transformation}
    & \thead{Symbolic\\shapes}
    & \thead{Transformer/\\LLM} \\
    \midrule

    BTD~\cite{btd}
    & Limited & N/S & Limited & N/S & N/S \\

    DnD~\cite{dnd}
    & N/S & N/S & Limited & N/S & N/S \\

    NEUROSCOPE~\cite{neuroscope}
    & Limited & N/S & Limited & N/S & N/S \\

    NeuroDeX~\cite{neurodex}
    & Limited & N/S & Limited & N/S & N/S \\

    \midrule
    \textbf{Ours}
    & \checkmark & \checkmark & \checkmark & \checkmark & \checkmark \\

    \bottomrule
  \end{tabular}
\end{table}

\textbf{Fused Operator Type Recovery.}
Existing approaches classify operators by selecting from a fixed, predefined set of categories, making them incapable of supporting arbitrary fusion patterns. Specifically, DnD~\cite{dnd} represents an entire kernel function by an abstract semantic tree (AST) and matches it with a set of predefined AST templates. The template set cannot cover all potential fusion combinations. BTD~\cite{btd} employs an LSTM-Attention model to predict the set of operators in a single kernel function. Although it supports a small set of fixed operator fusion patterns, it fails to determine the number and order of internal operator instances.
NeuroScope~\cite{neuroscope} predicts operator types from kernel input and output tensor values. Since its training set is constructed from a chosen set of operators, the method cannot handle diverse fused operators in practice.
Similarly, NeuroDeX~\cite{neurodex} relies on rules tailored to specific operators, such as analyzing function arguments to detect fusion between convolution and addition. Consequently, it supports only a limited set of fusion patterns in CNNs and cannot handle arbitrary operator fusion.

\textbf{Topology Recovery.}
Existing methods reconstruct model topology by analyzing data dependencies between kernel functions. However, because they cannot identify the primitive operators and their internal data dependencies within a fused kernel, they cannot recover the intra-kernel topology of fused operators.

\subsubsection{Challenge 2: Operator Metadata Recovery}

Existing methods cannot recover operator metadata, including operator attributes, tensor shapes, and operand roles, from fused operators. 

\textbf{Fused Operator Attribute Recovery.}
Existing methods extract loop variables and memory-access patterns from a kernel function and apply manually crafted rules to infer operator metadata. However, they cannot identify the memory-access boundaries of individual primitive operators within fused operators. Moreover, constructing rules that cover all possible fusion patterns is impractical.

Specifically, DnD~\cite{dnd} identifies loop variables and uses symbolic execution to recover operator expressions, from which it infers operator metadata using heuristic rules.
BTD~\cite{btd} analyzes address offsets and the read and write ranges of input tensors across a kernel function to infer tensor shapes. It therefore cannot determine the read and write ranges of individual primitive operators within a fused operator.
NeuroScope~\cite{neuroscope} uses a neural network to predict the shapes
of kernel input and output tensors, but cannot recover the shapes
of intermediate tensors within fused operators.
Similarly, NeuroDeX~\cite{neurodex} relies on rules tailored to the entire kernel to recover operator attributes, such as inferring convolution filter shapes from the loop structures of the entire function. It also cannot handle complex operator fusion patterns.

\textbf{Shape Transformations and Operand Roles.}
Transformers and LLMs frequently employ shape transformations such as indexing, slicing, and broadcasting, which may be implicitly encoded in memory access patterns within fused operators. Moreover, operators such as $\mathtt{slice}$ and $\mathtt{where}$ take multiple inputs with distinct semantic roles. Existing methods~\cite{btd,neuroscope,dnd,neurodex} typically rely on fixed rules or data dependencies across kernels to identify these roles. Consequently, these methods struggle to recover intermediate tensor shapes and operand roles within fused operators.

\textbf{Symbolic Shape.}
LLM operators often contain symbolic dimensions to support variable sequence lengths and batch sizes. These dimensions are determined at runtime rather than fixed at compile time. For example, in a tensor shape of $8 \times a_3$, $a_3$ denotes a symbolic dimension supplied through a kernel-function argument.
However, existing methods~\cite{btd,neuroscope,dnd,neurodex} rely primarily on concrete values in loop bounds or memory-access expressions to recover tensor shapes and therefore cannot infer symbolic dimensions. Specifically, DnD uses concrete loop-bound values, BTD relies on concrete memory-address offsets, NeuroScope uses kernel input and output tensor sequences, and NeuroDeX extracts concrete values from binary comparison instructions.

\subsubsection{Our Approach}

The above challenges primarily arise from a fundamental limitation of existing tools, namely their inability to decompile complex fused operators. Existing approaches identify or classify kernel functions based on predefined operator categories and support only a limited set of known fusion patterns. Consequently, they struggle to handle the diverse and increasingly complex fusion patterns produced by modern AI compilers.

To overcome this limitation, we propose a decompilation approach that combines LLM-based semantic reasoning with static and dynamic program analysis. By integrating the flexible reasoning capabilities of LLMs with the rigor and precision of program analysis techniques, our approach does not rely on a predefined catalog of operator combinations or fusion patterns. This enables it to generalize to diverse operator compositions and effectively decompile complex fused operators generated by modern AI compilers.


\section{Method}
\label{sec:method}

\newcommand{\stepnum}[1]{\tikz[baseline=(n.base)]\node[circle,fill=black,text=white,inner sep=1.1pt,font=\scriptsize\bfseries] (n) {#1};}

\begin{figure*}[t]
\centering
\includegraphics[width=1\textwidth]{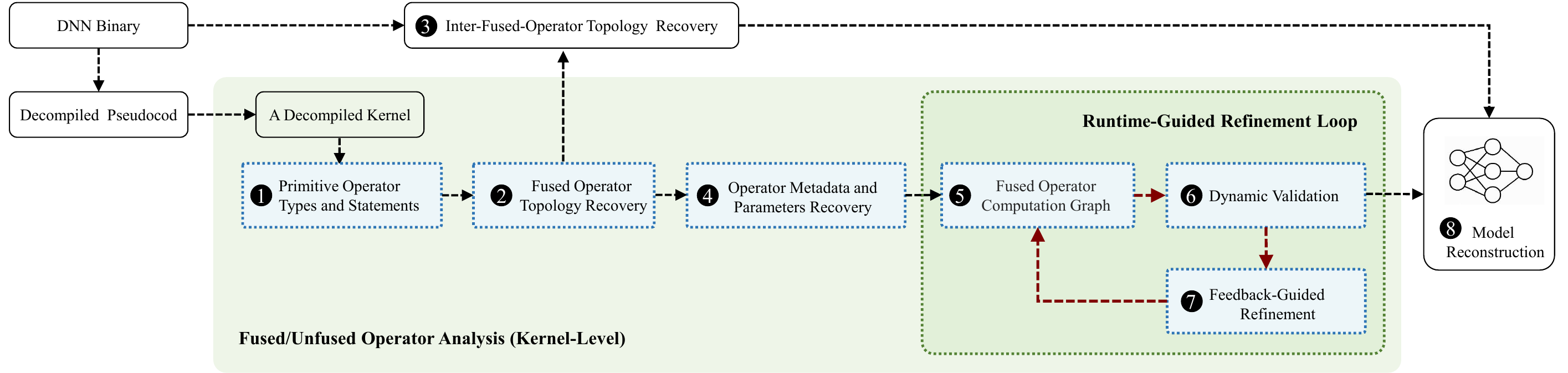}
\caption{Framework of DeFusion.}
\label{fig:framework}
\vspace{-3mm}
\end{figure*}

\textbf{Framework.}  Figure~\ref{fig:framework} illustrates the overall workflow, which consists of eight steps. Steps 1, 2, 4, 5, 6, and 7 recover the individual fused operators, while Steps 3 and 8 restore the model topology and reconstruct the model.
\stepnum{1} \emph{Fused operator type recovery.} (\S\ref{sec:type}) We use an LLM to analyze the decompiled C-like pseudocode of each kernel function and identify the primitive operator types and their corresponding statements.
\stepnum{2} \emph{Fused operator topology recovery.} (\S\ref{sec:topo}) DeFusion performs def-use analysis to recover the data dependencies and topology among primitive operators within each fused operator.
\stepnum{3} \emph{Topology recovery across fused operators.} DeFusion treats each fused operator as a node and recovers data dependencies among them using the starting addresses of tensor reads and writes collected at runtime.
\stepnum{4} \emph{Recovery of Fused Operator Metadata and Parameters.} (\S\ref{sec:attr} and \S\ref{sec:para}) DeFusion uses an LLM to recover operator metadata. Based on the recovered tensor information, it reads data from the corresponding base addresses at runtime and interprets the data as parameter tensors.
\stepnum{5} \emph{Fused Operator Computation Graph.} 
DeFusion constructs a computation graph for each fused operator from the recovered results. 
\stepnum{6} \emph{ Dynamic Validation.}  DeFusion then executes the original binary kernel and the recovered graph using identical inputs, compares their outputs, and collects runtime information and test errors. 
\stepnum{7}  \emph{ Feedback-Guided Refinement. }  (\S\ref{sec:loop})
When the outputs do not agree within a predefined tolerance, DeFusion provides the validation results to an LLM to refine the reconstructed graph. The validation and refinement are repeated until the outputs agree.
\stepnum{8} \emph{Model reconstruction.} (\S\ref{sec:ModelReconstruction}) DeFusion connects and assembles all fused operators that pass testing into a complete model computation graph according to the recovered data dependencies among them.

\subsection{Recovering Types of Fused Operators}
\label{sec:type}

Recovering the types of fused operators requires identifying their constituent primitive operator instances. Fusion patterns are highly diverse, and a single kernel function may contain an unknown number of interleaved or repeated instances. Moreover, instances of the same operator type may exhibit different code structures depending on the fusion context and compiler optimizations. Consequently, existing pattern-matching and classification-based methods struggle to handle diverse and complex fusion patterns.

Note that stripped binaries preserve the computations that implement operators but omit semantic metadata such as operator names and model structure. Operator types must therefore be inferred from the computational semantics encoded in the binary.

To this end, we use an LLM to recover the primitive operator types within fused operators. We first use IDA Pro \cite{idapro} to decompile kernel functions into C-like pseudocode. Compared with assembly code, decompiled C-like pseudocode provides a more structured representation that exposes program semantics more clearly to the LLM. Because stripped binaries lack metadata such as data types and symbols, the decompiled code may contain inaccuracies and may not be directly compilable or executable. Nevertheless, the decompiled code preserves rich computational semantics for operator-type recovery.

\begin{figure}[t]
    \centering

       \begin{minipage}[t]{0.58\linewidth}
        \vspace{0pt}
        \centering

        \begin{tcolorbox}[
          width=\linewidth,
          colback=white,
          colframe=promptgray,
          colbacktitle=promptgray,
          coltitle=white,
          title={Prompt Template},
          fonttitle={\bfseries\fontsize{7pt}{8pt}\selectfont},
          boxrule=0.6pt,
          arc=1mm,
          left=0.8mm,
          right=0.8mm,
          top=0.6mm,
          bottom=0.6mm
        ]
        \fontsize{8pt}{9pt}\selectfont

        \noindent Candidate primitive operator types: \{\} \\
        Reference examples of operator: \{\} \\
        Decompiled C-like pseudocode: \{\} \\
        \textbf{Task:} Identify all primitive operator instances from
        the candidate set in the target code:\\
        1. Identify every primitive operator instance in the C-like pseudocode. \\
        2. If an operator implementation is interleaved with other
   code or spans multiple noncontiguous regions, group all relevant
   segments and report them as a single instance. \\
        3. Report multiple instances of the same operator type separately. \\
        \noindent\textbf{Output Format:}
        JSON array:
        {[\{"index": ..., "operator": ..., "code\_segments": [...]\}]}

        \end{tcolorbox}

        \captionof{figure}{
            Prompt design for fused operator type recovery.
        }
        \label{fig:prompt-type-recovery}
    \end{minipage}
    \hfill
               \begin{minipage}[t]{0.4\linewidth}
        \vspace{0pt}
        \centering

        \includegraphics[
            width=\linewidth
        ]{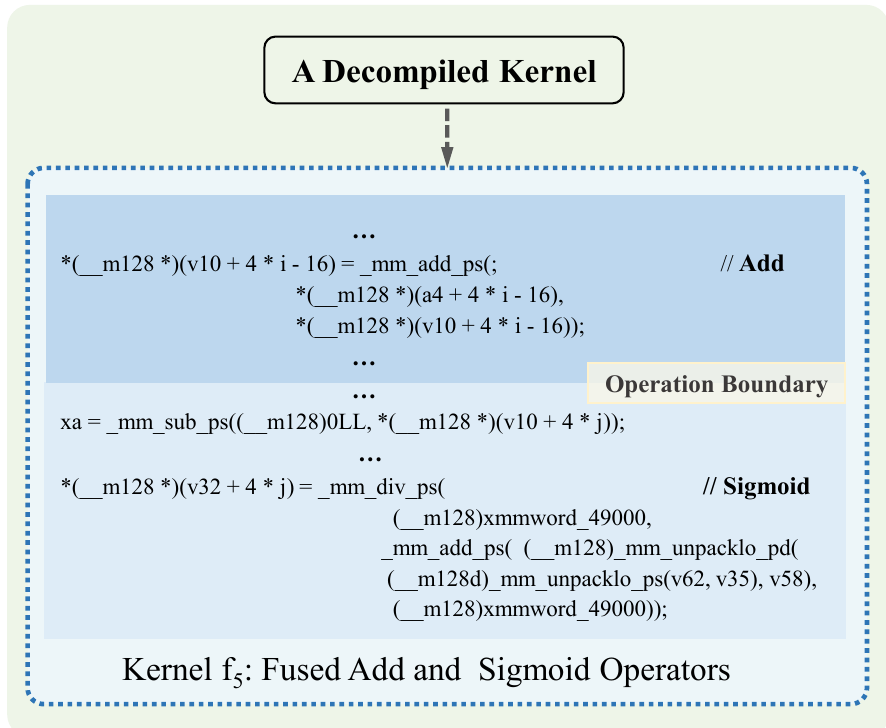}


        \captionof{figure}{
             Code fragments of primitive operators within a fused operator.
        }
        \label{fig:primitive-operator-boundaries}
    \end{minipage}

\end{figure}

\textbf{Prompt Design.} Fig. \ref{fig:prompt-type-recovery} illustrates the structure of the prompt, which consists of four parts. The first part is a broad candidate set covering primitive operator types across Transformer, CNN, and other neural networks. It restricts LLM predictions to valid primitive operator types and reduces spurious outputs. Although this candidate set is finite, its compositions can form diverse fusion patterns. The second part contains operator examples that illustrate the computational characteristics of different operators in decompiled code. We select 27 examples from representative Transformer and CNN models. To prevent data leakage, the example operator code does not appear in the test set. The third part provides the decompiled pseudocode of the target fused operator.

The last part instructs the LLM to identify every primitive operator instance in the kernel function and return its corresponding code segments. If the implementation of an operator is interleaved with other code or distributed across multiple noncontiguous regions, all relevant segments should be grouped and reported as a single instance. Multiple instances of the same operator type should be reported separately.

\textbf{Model Output.}
In the output, each primitive operator instance is associated with its operator type and the code segments that implement it. These fields establish the code boundaries of each instance, which are subsequently used to recover the operator metadata and topology of the entire fused operator. DeFusion does not require separate decomposition rules for different fusion patterns.
Figure~\ref{fig:primitive-operator-boundaries} shows an example where the code fragments of primitive operators and their boundaries within a fused operator are tagged using different colors. An example output is shown below.
\noindent
\begin{lstlisting}[
  basicstyle=\normalfont\fontsize{8pt}{9pt}\selectfont,
  lineskip={0pt},
  frame=none,
  breaklines=true,
  breakindent=0pt,
  breakautoindent=false,
  numbers=none,
  xleftmargin=0pt,
  aboveskip=2pt,
  belowskip=2pt
]
                                                      [ {index: 1, operator: MatMul, code_segments: [...]}, 
                                                        {index: 2, operator: Add, code_segments: [...]}, 
                                                        {index: 3, operator: Mul, code_segments: [...]}, 
                                                        {index: 4, operator: Pow, code_segments: [...]}, 
                                                        {index: 5, operator: Mul, code_segments: [...]},          ...  ]
\end{lstlisting}

Because the LLM infers operator types from the decompiled code, its predictions may contain errors. A subsequent runtime-guided stage (\S\ref{sec:loop}) refines these predictions.

\subsection{Topology Recovery}
\label{sec:topo}

Model topology recovery involves reconstructing the topology both within fused operators and among fused operators. Small CNNs usually have nearly linear structures, whereas Transformers and LLMs often contain nonlinear structures, making topology recovery more challenging.

In principle, recovering the model topology requires accurate data dependencies. 
During our experiments, we tried using an LLM to infer the topology of fused operators directly. 
Results show that the prediction contains errors because the LLM did not always reliably identify the data flows among primitive operators.
Therefore, we conduct def-use analysis within each fused operator to recover dependencies among primitive operators. For dependencies among fused operators, we use the runtime read and write addresses of tensors to identify data flows across operators and reconstruct the overall model topology.

\subsubsection{Recovering Topology Within Fused Operator}

Based on the primitive operator types and corresponding code segments identified in the previous stage, we perform def-use analysis to determine their data dependencies and then reconstruct the internal topology of each fused operator.

\textbf{Topology Recovery Algorithm.}
 Algorithm~\ref{alg:operator-defuse} reconstructs the internal topology of a fused operator. It takes the decompiled kernel C-like pseudocode $F$, the set of primitive operator instances $\mathcal{O}$, and their corresponding code segments as input, and outputs the corresponding computation subgraph $G=(\mathcal{O}, E)$.

The decompiled pseudocode is often incomplete and therefore cannot be parsed directly by Clang. The function \(\mathsf{NormalizeCode}\) supplies missing declarations for data types and intrinsic functions (Line~\ref{line:normalize-code}). The function \(\mathsf{Parse}\) then constructs an AST and a CFG from the normalized code (Line~\ref{line:parse-code}). Next, \(\mathsf{TensorDefUse}\), detailed in Algorithm~\ref{alg:x86-defuse}, extracts the tensor-definition set \textit{TensorDefs} and tensor-use set \textit{TensorUses} for each statement (Line~\ref{line:tensor-defuse}).
For each primitive operator instance $o_i$, the algorithm aggregates the definition and use sets of its associated statements into operator-level definition and use sets (Lines~\ref{line:aggregate-begin}--\ref{line:aggregate-end}) as follows:
\[
\begin{aligned}
\textit{OperatorDefs}[o_i]
 &=\bigcup_{s\in\mathsf{Statements}(o_i)}
   \textit{TensorDefs}[s],\\
\textit{OperatorUses}[o_i]
 &=\bigcup_{s\in\mathsf{Statements}(o_i)}
   \textit{TensorUses}[s].
\end{aligned}
\]


Subsequently, the algorithm constructs data-dependency edges between operator instances.
(Lines~\ref{line:edges-begin}--\ref{line:edges-end}). Let $B(o)$ denote the set
of basic blocks containing tensor read or write statements of operator instance $o$.
We define
\[
\mathsf{Precedes}(o_i,o_j)
\iff \exists b_i\in B(o_i),\,b_j\in B(o_j): b_i\leadsto b_j,
\]
where $b_i\leadsto b_j$ denotes CFG reachability. Thus, $o_i$ precedes $o_j$ if
some basic block of $o_i$ can reach a basic block of $o_j$. For each tensor $t$
used by $o_j$, all operators that define $t$ and precede $o_j$ are candidate
writers. If multiple candidates exist, $\mathsf{NearestWriter}$ selects the one
closest to $o_j$, denoted by $o_p$, to indicate that $o_p$ is the last operator writing to tensor $t$. Then we add the edge $(o_p,o_j)$ to $E$. Consequently, every tensor read by an operator forms a data dependency connection with the operator that wrote it. 
Finally, the algorithm returns the subgraph $G=(\mathcal{O},E)$.

\begin{algorithm}[t]
\small
\caption{Topology Construction within a Fused Operator}
\label{alg:operator-defuse}
\KwIn{Decompiled kernel function $F$; primitive-operator instances
$\mathcal{O}$ and their statement sets $\mathsf{Statements}(o)$ for o in $\mathcal{O}$}
\KwOut{Computation subgraph $G=(\mathcal{O},E)$}
$\textit{Code}\gets\mathsf{NormalizeCode}(F)$\\
  \label{line:normalize-code}
$(\textit{AST},\textit{CFG})\gets\mathsf{Parse}(\textit{Code})$\\
  \label{line:parse-code}
$(\textit{TensorDefs},\textit{TensorUses})\gets
  \mathsf{TensorDefUse}(\textit{AST},\textit{CFG})$\\
  \label{line:tensor-defuse}
\ForEach{$o_i\in\mathcal{O}$}{\label{line:aggregate-begin}
  $\textit{OperatorDefs}[o_i]\gets
    \bigcup_{s\in\mathsf{Statements}(o_i)}\textit{TensorDefs}[s]$\\
  $\textit{OperatorUses}[o_i]\gets
    \bigcup_{s\in\mathsf{Statements}(o_i)}\textit{TensorUses}[s]$ \label{line:aggregate-end}\\
}
$E\gets\emptyset$\\\label{line:edges-begin}
\ForEach{ $o_j\in\mathcal{O}$}{
  \ForEach{tensor $t\in\textit{OperatorUses}[o_j]$}{
    $W\gets\{o_i\mid t\in\textit{OperatorDefs}[o_i]\land
      \mathsf{Precedes}(o_i,o_j)\}$\\
    \If{$W\neq\emptyset$}{
      $o_p\gets\mathsf{NearestWriter}(W,o_j)$\\
      $E\gets E\cup\{(o_p,o_j)\}$\;\label{line:edges-end}  
    }
  }
}
\Return{$(\mathcal{O}, E)$}\;
\end{algorithm}

\paragraph{\textbf{Tensor Def-Use Analysis.}}
Line \ref{line:tensor-defuse} of Algorithm \ref{alg:operator-defuse} relies on results of the tensor def-use analysis, which is illustrated in Algorithm~\ref{alg:x86-defuse}.
Decompiled code often lacks reliable type information. For example, in
\texttt{*(a+b)}, the decompiled types of \texttt{a} and \texttt{b} may be
incorrect. 
We therefore infer the correct types from the expression structure during def-use analysis.
Lines~\ref{line:x86-find-roots} to~\ref{line:x86-init-alias} identify tensor
base addresses and scalar variables, such as loop indices and address offsets.
Then, Line~\ref{line:x86-memory-access} extracts memory read and write events
from each statement. Finally,
Lines~\ref{line:x86-update-alias} to~\ref{line:x86-add-use} resolve the
possible addresses of these events and construct the tensor definition
and use sets for each statement.

Let $\mathcal{V} = \mathcal{T} \cup \mathcal{S}$ denote the set of identifiers
in a function, where $\mathcal{T}$ denotes tensor base addresses, including
pointer function parameters and variables that point to the beginnings of
temporary buffers. $\mathcal{S}$ denotes scalar variables, such as loop
indices, data sizes, and address offsets.

\textbf{Memory Access Analysis.}
For each statement $s_i$, $\mathsf{GetMemoryAccesses}$ (Line~\ref{line:x86-memory-access} of Algorithm \ref{alg:x86-defuse}) analyzes pointer dereferences, array, and address arguments to memory operation APIs in $s_i$. 
It returns a set of memory access events, denoted by $\mathcal{M}_i$. Each
event is represented by a pair $(m, k)$, where $m$ is a memory location and
$k \in \{\mathrm{read}, \mathrm{write}\}$ denotes the access type. The analysis consists of two stages: memory location extraction and access type determination.

\emph{Memory Location Extraction.}
Given an address expression $e$, we collect the identifiers involved in its address computation as candidate base identifiers. Since identifiers in decompiled code often lack reliable type information, their syntactic positions alone cannot reliably determine the actual memory base. We therefore exclude scalar variables in $\mathcal{S}$ and select an identifier as the base $a$ if it belongs to the tensor base addresses $\mathcal{T}$ or aliases an identifier in $\mathcal{T}$. The remaining terms form the offset $\delta$, which may contain loop indices, scale factors or constants. We define $\mathsf{Memory}(e)$ as the normalization of $e$ into the memory location $m=\langle a,\delta\rangle$.
$\mathsf{Memory}$ is recursively applied to memory-related subexpressions to extract memory locations nested within larger expressions.

For example, consider \texttt{*({\_\_}m128 *)(v18 + 4 * v256 + 16)}. If \texttt{v18} aliases an identifier in $\mathcal{T}$ and $\texttt{v256}\in\mathcal{S}$, we identify \texttt{v18} as the base and obtain $\mathsf{Memory}(e)=\langle\texttt{v18},\,4\mathbin{*}\texttt{v256}+16\rangle$.

This normalization also handles address expressions commonly produced by decompilers such as IDA, where the identifier appearing as the array base may not be the actual memory base. For example, in \texttt{v7[a3 - 443904]}, the address is computed from \texttt{v7 + a3 - 443904}. If $\texttt{v7}\in\mathcal{S}$ and \texttt{a3} aliases an identifier in $\mathcal{T}$, we identify \texttt{a3} as the base and normalize the expression as $\mathsf{Memory}(e)=\langle\texttt{a3},\,\texttt{v7}-443904\rangle$. 

\emph{Memory Access Extraction.}
Accordingly, we determine the access
type of each location from its operand role in the statement and define the
following rules for extracting memory access events:
\[
\begin{aligned}
\mathsf{Access}(\mathsf{deref}_{\kappa}(m))
  &= \{(m,k)\mid k\in\kappa\},\\
\mathsf{Access}(\mathsf{load}(m))
  &= \{(m,\mathsf{read})\},\\
\mathsf{Access}(\mathsf{store}(m,v))
  &= \{(m,\mathsf{write})\}\cup\mathsf{Access}(v),\\
\mathsf{Access}(\mathsf{copy}(m_d,m_s,n))
  &= \{(m_d,\mathsf{write}),(m_s,\mathsf{read})\}
     \cup\mathsf{Access}(n).
\end{aligned}
\]

Here, $\mathsf{Access}$ denotes the operation that recursively extracts
memory access events from expressions and statements.
$\mathsf{deref}_{\kappa}(m)$ denotes a dereference of memory location $m$, where $\kappa \in \{\mathsf{read},\mathsf{write}\}$specifies its access type according to the usage context of $m$.

For memory operation APIs (e.g., \(\_mm\_storeu\_ps\) in the Intel
SSE instruction set), load and store operations correspond to
\(\mathsf{read}\) and \(\mathsf{write}\) events, respectively. A copy operation
corresponds to a \(\mathsf{read}\) event on the source address and a
\(\mathsf{write}\) event on the destination address. All extracted events
constitute \(\mathcal{M}_i\) returned at Line~\ref{line:x86-memory-access}.


\begin{algorithm}[t]
\small
\caption{TensorDefUse}
\label{alg:x86-defuse}

\KwIn{Clang AST and CFG of a kernel function}
\KwOut{\textit{TensorDefs} and \textit{TensorUses}}

\(\mathcal T\gets\mathsf{FindTensorRoots}(\textit{AST})\)\
\label{line:x86-find-roots}

\(\mathcal S\gets\mathsf{FindScalarVars}(\textit{AST})\)\

\(\mathcal P_0\gets\{(t,\{t\})\mid t\in\mathcal T\}\)\
\label{line:x86-init-alias}

\ForEach{statement \(s_i\) in the CFG}{
\(\mathcal M_i\gets
    \mathsf{GetMemoryAccesses}(s_i,\mathcal T,\mathcal S)\)\
\label{line:x86-memory-access}
}

\(\mathcal P^\star\gets
  \mathsf{PropagateTensorRoots}(\textit{CFG},\mathcal T,\mathcal S,\mathcal P_0)\)\
\label{line:x86-update-alias}

\ForEach{statement \(s_i\) in the CFG}{
\(\textit{TensorDefs}[s_i]\gets\emptyset\)\
\(\textit{TensorUses}[s_i]\gets\emptyset\)\

\ForEach{\((m,k)\in\mathcal M_i\)}{
\label{line:each-m}
\ForEach{\(t\in\mathsf{Roots}(m,\mathcal{P}_i^\star)\)}{
\label{line:x86-resolve}
\eIf{\(k=\mathsf{write}\)}{
\label{line:x86-classify-access}
\(\textit{TensorDefs}[s_i]\gets
          \textit{TensorDefs}[s_i]\cup\{t\}\)\
}{
\(\textit{TensorUses}[s_i]\gets
          \textit{TensorUses}[s_i]\cup\{t\}\)\
\label{line:x86-add-use}
}
}
}
}

\Return{\((\textit{TensorDefs},\textit{TensorUses})\)}\
\end{algorithm}

\textbf{Tensor Root Analysis.}
Tensor addresses may be propagated through temporary pointers. A pointer
variable may therefore point to different tensor roots at different program
points. We represent this information using a flow-sensitive points-to
state $\mathcal{P}$, which maps each pointer variable to the set of tensor
roots it may point to.

For an address expression with base address $a$, we define its possible
tensor roots under $\mathcal{P}$ as
\[
\mathsf{Roots}(a,\mathcal{P})
=
\begin{cases}
\{a\}, & a\in\mathcal{T},\\
\mathcal{P}(a), & \text{otherwise}.
\end{cases}
\]
Thus, each tensor root resolves to itself, while a temporary pointer resolves
to the tensor roots in its current points-to set.

Line~\ref{line:x86-update-alias} invokes
$\mathsf{PropagateTensorRoots}$ to perform an intraprocedural, flow-sensitive
points-to analysis. For an address assignment $x=e$, the analysis identifies
the base address $a$ in $e$ and resolves the possible tensor roots of $e$ as
\[
\mathsf{Roots}(e,\mathcal{P})
=
\mathsf{Roots}(a,\mathcal{P}).
\]
The points-to set of $x$ is updated as follows:
\[
\mathcal{P}(x)
=
\mathsf{Roots}(e,\mathcal{P}),
\]
while the points-to sets of all other pointer variables remain unchanged.

For each basic block $B$, let $\mathcal{P}_{\mathrm{in}}^B$ and
$\mathcal{P}_{\mathrm{out}}^B$ denote the points-to states at the entry and
exit of $B$, respectively. At a join point of the control-flow graph, the
incoming points-to state is the pointwise union of the outgoing states of
all predecessor blocks:
\[
\mathcal{P}_{\mathrm{in}}^B(x)
=
\bigcup_{B'\in\mathsf{Pred}(B)}
\mathcal{P}_{\mathrm{out}}^{B'}(x).
\]

The analysis solves these dataflow relations using a forward worklist
algorithm. Whenever the input or output state of a basic block changes, its
successors are added back to the worklist for reprocessing. The analysis
terminates when the worklist becomes empty, at which point the points-to
states of all reachable blocks no longer change. Since each points-to set is
drawn from the finite set of tensor roots and state updates only add roots
through set union, each state can change only finitely many times, which
guarantees termination.

We denote the points-to state at the program point immediately after
statement $s_i$ by $\mathcal{P}_i^\star$.
For each memory-access event $(m,k)\in\mathcal{M}_i$ obtained at
Line~\ref{line:x86-memory-access}, we resolve its possible tensor roots
using $\mathcal{P}_i^\star$. Specifically, for a memory address
$m=\langle a,\delta\rangle$, tensor-root resolution depends only on its
base address $a$:
\[
\mathsf{Roots}(m,\mathcal{P}_i^\star)
=
\mathsf{Roots}(a,\mathcal{P}_i^\star).
\]
The offset $\delta$ does not affect tensor-root resolution.

For each resolved
tensor root $t$, Lines~\ref{line:x86-classify-access}--\ref{line:x86-add-use}
update the result according to the access type $k$. If
$k=\mathsf{write}$, $t$ is added to $\mathit{TensorDefs}[s_i]$. If
$k=\mathsf{read}$, $t$ is added to $\mathit{TensorUses}[s_i]$. When a
memory location may point to multiple tensor roots, all possible tensor
definitions and uses are preserved.

In neural network binaries, tensors are typically monolithic data objects without nested fields, and buffer reuse is limited to intermediate tensors of equal size. Therefore, we do not need to perform field-sensitive data-flow analysis.

Finally, the algorithm returns \textit{TensorDefs} and
\textit{TensorUses}, which are used by
Algorithm~\ref{alg:operator-defuse} to determine the read and write sets of
each operator.

\subsubsection{Topology Recovery across Fused Operators}\label{sec:global-topology}
In the binary, each fused operator
corresponds to a kernel function, and the addresses of its input and output
tensors are passed through function arguments.
DeFusion recovers data dependencies between fused operators according to tensor read and
write addresses collected at runtime. 

We instrument the binary to record the kernel execution order during model
inference and the tensor addresses read and written by each invocation. If an
address written by one fused operator is later read by another, we add a data
flow edge between the corresponding nodes. 
\setlength{\benchmarktablewidth}{0.45\columnwidth}

\begin{wrapfigure}{R}{\benchmarktablewidth}
    \centering
    \includegraphics[width=\linewidth]{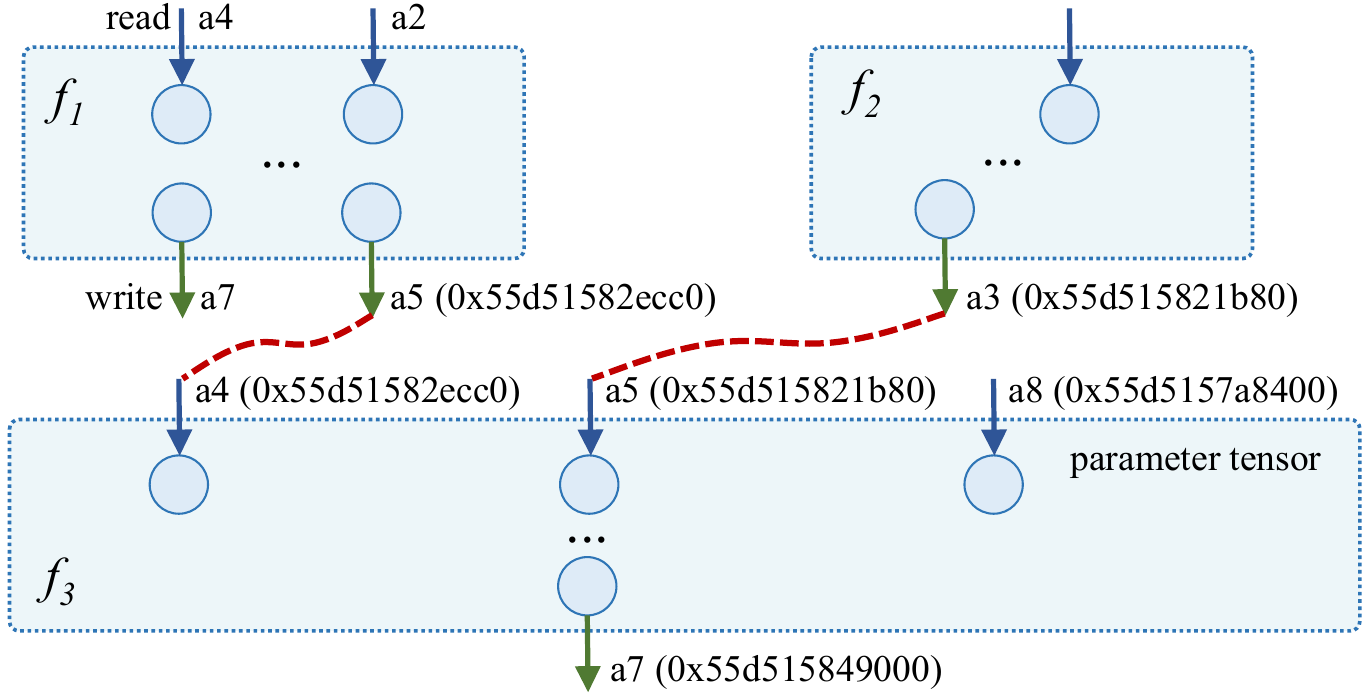}
    \caption{Tensor data dependencies across fused operators
    (function call trace: \(f_1\), \(f_2\), \(f_3\)).}
    \label{fig:topo}
\end{wrapfigure}
In detail, based on the topology recovered within each fused operator, DeFusion identifies the argument identifiers associated with each fused operator, then extracts their runtime base addresses from the corresponding registers.

As shown in Fig.~\ref{fig:topo}, \texttt{aX} denotes the $X$-th function argument in the decompiled code. Its corresponding binary argument register holds either a tensor base address or a constant. 
In the figure, \texttt{a5} in $f_1$ denotes the base-address argument of a written tensor, whose runtime address is \texttt{0x55d51582ecc0}. Since \texttt{a4} in $f_3$ reads a tensor at the same address, DeFusion establishes a data flow edge between the tensors associated with \texttt{a5} in $f_1$ and \texttt{a4} in $f_3$. Similarly, \texttt{a3} in $f_2$ writes to address \texttt{0x55d515821b80}, which is also read by \texttt{a5} in $f_3$. This establishes a data flow edge between the corresponding tensors. In addition, \texttt{a8} in $f_3$ reads a tensor at \texttt{0x55d5157a8400}. Since no preceding write to this address is observed during inference, DeFusion treats the tensor as a model parameter or an external model input.


Additionally, because a physical address may be overwritten multiple times during
execution, we track the kernel execution order and associate each read with the
most recent preceding write to that address. This temporal matching
distinguishes logically distinct tensors that reuse the same physical memory.

Accurate graph reconstruction requires identifying tensor access identifiers and dynamically tracking tensor runtime addresses and contents. We tried using an LLM to infer the topology. Results show that it does not always reliably identify tensor identifiers. Therefore, we employ static analysis and dynamic binary analysis to recover the computation graph topology.

Finally, we combine the data flow edges between fused operators with the edges
recovered within each fused operator to reconstruct the complete model
topology.

\subsection{Metadata Recovery for Fused Operators}
\label{sec:attr}

The metadata associated with fused operators includes operator attributes, tensor shapes and data types, and operand roles.
A fused operator may contain multiple primitive operators, each of which may have its own set of attributes (see Table~\ref{tab:supported_attrs}).
In principle, the same operator may exhibit different memory-access patterns depending on its attributes.
For example, $\text{concat}$ along the leading dimension requires only sequential copying of the input tensors, whereas $\text{concat}$ along an intermediate dimension requires blocks of the input tensors to be copied alternately to noncontiguous output locations. Similarly, applying $\text{broadcast\_to}$ along different dimensions can produce different memory-access patterns, including contiguous writes and repeated copying across blocks.
Moreover, compiler optimizations, operator fusion strategies, and symbolic shapes further complicate code structure and the transformations applied to intermediate tensors.
Therefore, existing methods that infer attributes from memory access patterns cannot reliably recover attributes from Transformer and LLM binaries.
To address these challenges, we leverage an LLM to recover operator attributes and tensor information.

\textbf{Prompt Design.}
The prompt template is illustrated in Fig.~\ref{fig:prompt-attribute-recovery}. 
It consists of four distinct parts: the decompiled kernel code, the primitive operator types, the topology of the fused operator, 
and the recovery targets, which include operator attributes, tensor shapes, and operand roles. 
The attributes and operand roles to be recovered for each operator type are summarized in Table~\ref{tab:supported_attrs}.

\begin{figure}[t]
\centering

\begin{minipage}[t]{0.55\linewidth}
\vspace{0pt}
\centering

\begin{tcolorbox}[
  width=\linewidth,
  colback=white,
  colframe=promptgray,
  colbacktitle=promptgray,
  coltitle=white,
  title={Prompt Template},
  fonttitle={\bfseries\fontsize{7pt}{8pt}\selectfont},
  boxrule=0.6pt,
  arc=1mm,
  left=0.8mm,
  right=0.8mm,
  top=0.6mm,
  bottom=0.6mm
]
\fontsize{8pt}{9pt}\selectfont

\noindent Decompiled C-like pseudocode: \{\} \\
Operator instances: \{\} \\
Operator topology: \{\} \\
Operator metadata to recover: \{\} \\
\textbf{Task:} For each operator, output its attributes and the operand role, identifier, shape, and data type of each input and output tensor. Represent dynamic dimensions using the corresponding function arguments as symbolic dimensions.

\end{tcolorbox}

\captionof{figure}{Prompt for attribute and tensor shape recovery.}
\label{fig:prompt-attribute-recovery}

\end{minipage}
\hfill
\begin{minipage}[t]{0.42\linewidth}
\vspace{10pt}
\centering

\begin{lstlisting}[
  basicstyle=\normalfont\fontsize{8pt}{9pt}\selectfont,
  frame=none,
  breaklines=true,
  numbers=none,
  xleftmargin=0pt,
  aboveskip=0pt,
  belowskip=0pt
]
      operator instance id:  4
      operator:  where
      input:
              condition: [v143, [a2, a3, a3], bool]
              x: [a7, [1, 1, 1], float32]
              y: [v142, [a2, a3, a3], float32]
      output:
              [a6, [a2, a3, a3], float32]
\end{lstlisting}
\vspace{10pt}
\captionof{figure}{LLM prediction of operator metadata.}
\label{fig:output-attribute}

\end{minipage}

\end{figure}










\textbf{Model Output.}
The LLM produces structured recovery results for each operator in the fused
kernel, including operator attributes, inputs and outputs, tensor
identifiers, shapes, data types, and constant properties. Figure~\ref{fig:output-attribute}
shows an example of the recovered results.

We also prompt the LLM to predict the type of each primitive operator within a fused operator.
The prompt includes the type-inference results from Stage~\stepnum{1} and the topology recovered through def-use analysis in Stage~\stepnum{2}.
Given this information, the LLM can correct inaccurate type predictions from Stage~\stepnum{1}.
We observed one such correction in our experiments.
Nevertheless, the recovered metadata produced at this stage may still contain errors. We refine these results during the runtime-guided refinement stage described in Subsection~\ref{sec:loop}.

\subsection{Parameter Recovery}\label{sec:para}
 Input tensors not produced by preceding fused operators are classified as either model inputs or parameters. 
DeFusion identifies model inputs based on operator and tensor characteristics, 
and treats the remaining tensors as parameters.  For example, in Fig.~\ref{fig:topo}, \texttt{a8} in $f3$ is identified as a parameter tensor. 
For each parameter tensor, DeFusion identifies its corresponding argument register 
and instruments the binary to capture the tensor base address during execution. 
It then computes the memory range based on the recovered tensor shape and data type, 
reads the corresponding data from runtime memory, and reconstructs the complete parameter tensor.

\subsection{Runtime-Based Patching} \label{sec:patch}

Recovering certain tensor data types, operator types, and operator metadata requires information available only at runtime. 
We therefore incorporate runtime information to complement static analysis and improve model decompilation.

\textbf{Tensor Data Type Completion.}
Stripped binaries lack explicit data-type information. 
Decompiling tools such as IDA Pro infer data types primarily from instruction semantics and the widths of register and memory accesses, 
leaving some tensor types unresolved. 
During metadata recovery (\S\ref{sec:attr}), we record the element size in bytes for each tensor whose exact data type cannot be determined. 
Because the same logical tensor may appear in multiple kernel functions, its data type may be known in one function but unresolved in another. 
We therefore match tensor occurrences using read-write relationships across fused operators and propagate known data types 
to unresolved occurrences. 
These relationships are recovered through runtime instrumentation during global topology recovery, 
as described in Subsection~\ref{sec:global-topology}.

\textbf{Metadata Recovery and Operator Type Fix.}
Recovering metadata of specific operators, such as \texttt{take} and \texttt{slice}, requires dynamic runtime information. 
The \texttt{take} operator gathers elements from an input tensor according to an indices tensor and copies the selected 
elements into the output tensor. 
Since the input tensor typically contains more elements than those selected by the indices, 
the amount of copied data does not reflect the shape of the original data tensor. 
Therefore, we identify the data tensor based on the characteristics of runtime input values and recover its shape accordingly. 
The \texttt{slice} operator extracts a contiguous sub-tensor from an input tensor along specified dimensions using slicing parameters 
(e.g., start, end, and stride).
When both input and output shapes contain symbolic dimensions, neither static analysis nor the LLM can determine the concrete slicing ranges and may even misclassify the operation as \texttt{reshape}. 
We therefore leverage concrete runtime input and output tensor shapes to recover the slicing attributes.

\subsection{Runtime-Guided Refinement Loop}\label{sec:loop}
LLM-based inference may produce incorrect recovery results. 
We therefore validate each result through dynamic testing. If validation fails, we provide the resulting test feedback to the LLM to refine the recovery result further.

\begin{figure*}[t]
\centering
\includegraphics[width=0.8\textwidth]{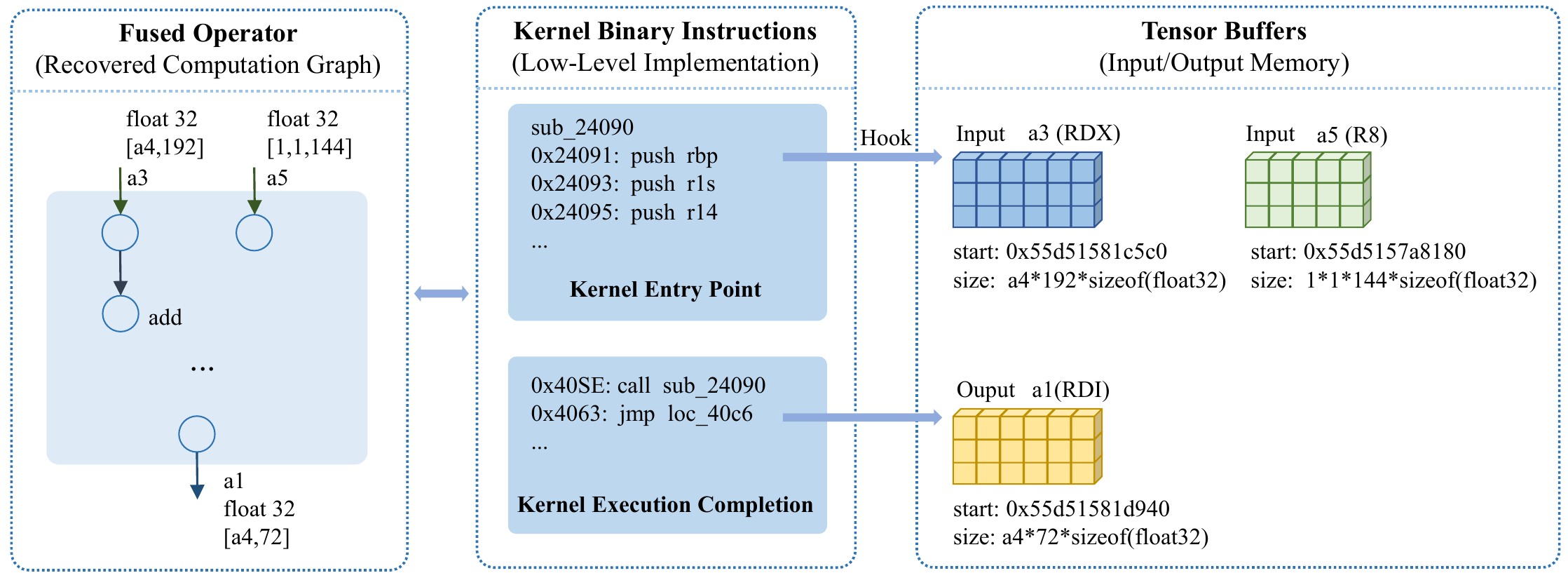}
\caption{{{Recovered fused operator computation graph, its corresponding kernel functions, and runtime tensor buffer information}}}
\label{fig:Validation}
\end{figure*}

\subsubsection{Dynamic Validation}

To validate the recovered results, DeFusion dynamically tests each
recovered fused operator. DeFusion instruments the original binary to capture the runtime
values of input and output tensors of each kernel. It also extracts the concrete values of symbolic dimensions from the corresponding registers.

DeFusion then constructs an executable computation graph from the recovered operator types, 
 topology, and operator metadata. 
The graph takes tensors read from outside the fused operator as inputs and tensors ultimately written by it as outputs. 
Recovered tensor shapes retain symbolic expressions, such as \texttt{a\_x} or \texttt{a\_x} $\times$ \texttt{a\_y}. 
These expressions are instantiated with concrete values captured during binary execution.

Figure~\ref{fig:Validation} shows an example computation graph of a fused operator, its corresponding kernel function, and tensor buffer information captured at runtime. In the computation graph, \texttt{a5} and \texttt{a3} are input tensors, \texttt{a1} is the output tensor, and \texttt{a4} denotes a symbolic dimension. DeFusion instruments the binary at the kernel entry and completion points to capture input and output tensor data, respectively. Specifically, it obtains the input buffer base addresses for \texttt{a3} and \texttt{a5} from RDX and R8, and the output buffer base address for \texttt{a1} from RDI. Using the instantiated tensor shapes and data types, DeFusion determines the memory ranges to read, captures the inputs at kernel entry, and captures the output upon kernel completion.


DeFusion executes the recovered graph and the original binary using the same input tensors and compares their outputs. A fused operator passes validation if the outputs are identical or differ only due to floating-point arithmetic, with a mean error threshold of $t=10^{-3}$ used in our experiments. Otherwise, DeFusion feeds runtime information and validation errors back to the LLM to guide iterative corrections until validation passes.

During reconstruction (Section~\ref{sec:ModelReconstruction}), DeFusion sequentially validates each fused operator using preceding graph outputs as inputs and the original binary's intermediate outputs as references. After reconstruction, DeFusion validates the complete model using inputs of varying lengths from the validation set according to the procedure described in (Section~\ref{sec:end-to-end}).
If the reconstructed model fails validation, DeFusion revalidates each fused operator with different inputs to identify and correct errors. This process repeats until the reconstructed model passes validation.



\subsubsection{Feedback-Guided Refinement.}
For recovery results that fail dynamic validation, DeFusion invokes an LLM again with the feedback generated during validation to correct the recovered results.

\newlength{\promptfigurewidth}
\setlength{\promptfigurewidth}{0.5\columnwidth}

\setlength{\intextsep}{2pt}

\begin{wrapfigure}[10]{r}[0pt]{\promptfigurewidth}
    \centering

    \begin{tcolorbox}[
        width=\linewidth,
        colback=white,
        colframe=promptgray,
        colbacktitle=promptgray,
        coltitle=white,
        title={Prompt Template},
        fonttitle={\bfseries\fontsize{7pt}{8pt}\selectfont},
        boxrule=0.6pt,
        arc=1mm,
        left=0.8mm,
        right=0.8mm,
        top=0.6mm,
        bottom=0.6mm
    ]

\fontsize{8pt}{9pt}\selectfont
\noindent Dynamic execution information: \{\} \\
Validation errors: \{\} \\
Decompiled kernel C-like pseudocode: \{\} \\
Previous recovery result: \{\} \\
\textbf{Task:} Analyze the above information, use the dynamic execution results and validation errors to identify errors in the previous recovery result, and output the complete revised recovery result.
\end{tcolorbox}

    \vspace{-14pt}

    \caption{Prompt design for graph refinement.}
    \label{fig:prompt-refinement}
\end{wrapfigure}

The prompt consists of four parts: the decompiled kernel C-like pseudocode, dynamic execution information, validation errors, and the result from the preceding recovery stage. Dynamic execution information includes primitive operator execution records, operator metadata, and the first eight elements of each tensor. The validation errors include shape mismatches, execution exceptions, and numerical discrepancies between the outputs of the original binary and the recovered computation graph.
 A simplified prompt template is shown in Fig.~\ref{fig:prompt-refinement}.

DeFusion then revalidates the revised result until validation succeeds, forming an iterative refinement loop. In our experiments, all results that failed the initial validation passed after one round of feedback-based refinement.

DeFusion’s repair mechanism spans the entire recovery process. 
Subsequent reasoning can revise earlier results based on new information. 
Particularly, validation results can supply more information to support further error correction. 
In contrast, prior work~\cite{btd,neuroscope,dnd,neurodex} lacks automatic repair mechanisms and requires manual correction when operator 
recovery fails.

\par
\subsection{Model Reconstruction}\label{sec:ModelReconstruction}

DeFusion connects fused operators according to their tensor data dependencies to reconstruct the complete model computation graph. 


\textbf{Model Inputs.} DeFusion identifies model inputs based on tensor shapes and runtime value characteristics. For example, among generic Transformer model inputs, \texttt{input\_ids} typically exhibit irregular token index sequences, \texttt{attention\_mask} is typically a binary sequence distinguishing valid and padded positions, \texttt{position\_ids} typically form monotonically increasing position sequences, and \texttt{token\_type\_ids} typically consist of a small set of discrete integer values. The identified tensors are designated as model inputs. Other types of model inputs are inferred similarly from their tensor shapes and runtime value characteristics.

\section{Evaluation}
\label{sec:eval}

\subsection{Implementation}
\label{sec:impl}

\par
\setlength{\benchmarktablewidth}{0.49\columnwidth}
\begin{wraptable}{r}{\benchmarktablewidth}
    \centering
    \footnotesize
    \caption{Benchmark models. Transformer/LLM binaries (top) and CNN
    binaries (bottom). \#Op.: number of operators.
    Dyn.: symbolic dimension.}
    \label{tab:models}

    \begin{adjustbox}{max width=\benchmarktablewidth}
        \begin{tabular}{l @{\hspace{2pt}} rrcc}
            \toprule
            Model & Parameters & Binary Size & \#Op. & Dyn.\\
            \midrule
            \multicolumn{5}{l}{\emph{Transformer / LLM}}\\

            Qwen2-7B\cite{qwen2_7b}
                & 7615616576 & 28.38GB & 6962 & \checkmark\\
            Llama-3.2-3B\cite{llama32_3b}
                & 3606752320 & 13.44GB & 6822 & \checkmark\\
            GPT-Neo-1.3B~\cite{gpt-neo}
                & 1519165440 & 5.30GB & 3360 & \checkmark\\
            OPT-1.3B~\cite{opt}
                & 1418715136 & 5.29GB & 2683 & \checkmark\\
            GPT-Neo-125M\cite{gpt_neo_125m}
                & 125198592 & 633.45MB & 2025 & \checkmark\\
            OPT-125M\cite{opt_125m}
                & 125239296 & 625.72MB & 1744 & \checkmark\\
            SPECTER~\cite{specter}
                & 109348352 & 417.67MB & 1500 & \checkmark\\
            TinyBERT~\cite{tinybert}
                & 14351384 & 55.16MB & 441 & \checkmark\\
            BERT-phishing~\cite{2019bert}
                & 335144448 & 1.25GB & 2455 & \checkmark\\
            DPR-ctx-encoder~\cite{DPR-ctx-encoder}
                & 108892160 & 415.93MB & 1500 & \checkmark\\

            \midrule
            \multicolumn{5}{l}{\emph{CNN}}\\

            ResNet18~\cite{resnet}
                & 11684712 & 44.91MB & 113 & \\
            Mnist
                & 42608 & 0.466MB & 60 & \\
            MobileNet~\cite{mobilenets}
                & 3487800 & 13.97MB & 295 & \\
            VGG16~\cite{vgg}
                & 138357544 & 528.08MB & 38 & \\
            InceptionV3~\cite{Inception}
                & 23817352 & 91.78MB & 215 & \\
            EfficientNet~\cite{efficientnet}
                & 21381536 & 82.44MB & 502 & \\
            ShuffleNet~\cite{shufflenet}
                & 2292378 & 9.53MB & 261 & \\
            Lenet~\cite{lenet}
                & 61674 & 0.452MB & 12 & \\

            \bottomrule
        \end{tabular}
    \end{adjustbox}
\end{wraptable}

We implemented DeFusion, whose core modules  comprise approximately 14K lines of code (shown in Table 1 in the Appendix). 
We use IDA Pro 9.0 to decompile stripped neural network binaries. These binaries contain neither model names nor operator names. Operator types and attributes are encoded only in low-level computation logic, while model weights are embedded in the binaries as constant data.

For LLM-based operator type inference, the input contains only decompiled C-like pseudocode that implements the operator computation, without model names or operator names. The prompt includes 27 examples of operators drawn from gpt2-turkish-900m~\cite{gpt2-turkish-900m}, internlm2-tiny-random~\cite{internlm2}, llama-chinese-81M~\cite{llamachinese81m}, DenseNet~\cite{DenseNet}, GoogLeNet~\cite{GoogLeNet}, and mixnet\_l~\cite{mixnet}. None of these models appears in our test set, and no identical operator code snippets are included in the test set.

We use Intel PIN to dynamically instrument the target binaries to trace function calls, record tensor addresses, and extract model parameters.

\subsection{Experimental Setup}
\label{sec:eval-setup}
The evaluation addresses three research questions.
\begin{itemize}
  \setlength{\itemsep}{0pt}
  \setlength{\parsep}{0pt}
  \setlength{\topsep}{0pt}
  \setlength{\partopsep}{0pt}
    \item \textbf{RQ1:} Can DeFusion identify the primitive operators within fused operators?
    \item \textbf{RQ2:} Can DeFusion recover operator metadata in CNNs, Transformers, and LLMs?
    \item \textbf{RQ3:} Can DeFusion decompile neural network binaries end-to-end?
\end{itemize}

\noindent\textbf{Benchmark.}
We construct a benchmark suite consisting of 4 Transformer encoders, 6 Transformer decoders, and 8 CNN models. Four of the Transformer decoders have more than one billion parameters.
 Table~\ref{tab:models} summarizes the number of parameters, binary size, number of operators, and dynamic shape information for each model. All models are obtained from either the ONNX Model Zoo~\cite{onnxmodelzoo} or Hugging Face and are compiled with TVM~\cite{tvm2018} (commit 0.21.dev119+aee96e64b), with all optimization passes enabled. Detailed model information is provided in our artifact.
 We exclude another AI compiler Glow~\cite{rotem2018glow}, because it does not fully support several LLM operators in the benchmark. Overall, the benchmark evaluates decompilation on optimized neural network binaries that reflect realistic compiler-optimized deployment settings. All evaluated binaries are stripped of their symbol tables and therefore contain no model names or operator names. More discussion of the benchmark is provided in the Appendix.

\begin{table}[t]
    \centering
    \footnotesize
    \setlength{\tabcolsep}{2.5pt}
    \caption{Operator type recovery for primitive operators within fused
    operators and for unfused operators across LLMs.
    \textit{The remaining incorrect inferences can be corrected during
    the subsequent runtime-guided refinement stage}.}
    \label{tab:type}
\vspace{-2mm}
\begin{tabular*}{\textwidth}{
    @{\extracolsep{\fill}}
    l
    r@{\hspace{4pt}}r
    @{\hspace{16pt}}
    r@{\hspace{4pt}}r
    @{\hspace{16pt}}
    r@{\hspace{4pt}}r
    @{\hspace{16pt}}
    r@{\hspace{4pt}}r
    @{}
}
\toprule

\multirow{2}{*}{Model}
& \multicolumn{2}{c}{GPT-5.4}
& \multicolumn{2}{c}{Kimi-k3}
& \multicolumn{2}{c}{Claude-Opus-4.6}
& \multicolumn{2}{c}{Qwen3.7-Max}  \\[-2pt]

\cmidrule(lr){2-3}
\cmidrule(lr){4-5}
\cmidrule(lr){6-7}
\cmidrule(lr){8-9}
     & Recall &  F1 & Recall &  F1 & Recall &  F1 & Recall &  F1 \\[-2pt]
    \midrule
    \multicolumn{9}{l}{\emph{Transformer / LLM}}\\[-2pt]
     Qwen2-7B        & 99.0\% & 99.5\% & 90.9\% & 94.2\% & 97.0\% & 98.5\% & 88.9\% & 92.2\% \\
     Llama-3.2-3B    & 99.0\% & 99.5\% & 96.9\% & 96.9\% & 99.0\% & 99.5\% & 93.9\% & 94.4\% \\
     GPT-Neo-1.3B    & 98.6\% & 99.3\% & 97.2\% & 98.6\% & 97.2\% & 98.6\% & 97.2\% & 97.9\% \\
     OPT-1.3B        & 100.0\% & 100.0\% & 100.0\% & 100.0\% & 100.0\% & 100.0\% & 100.0\% & 100.0\% \\
     GPT-Neo-125M    & 98.7\% & 99.4\% & 97.5\% & 90.6\% & 97.5\% & 98.7\% & 94.9\% & 96.2\% \\
     OPT-125M        & 100.0\% & 100.0\% & 100.0\% & 100.0\% & 100.0\% & 100.0\% & 98.7\% & 98.1\% \\
     SPECTER         & 98.0\% & 98.0\% & 98.0\% & 88.9\% & 95.9\% & 96.9\% & 95.9\% & 97.9\% \\
     TinyBERT        & 98.0\% & 98.0\% & 98.0\% & 99.0\% & 96.0\% & 97.0\% & 98.0\% & 99.0\% \\
     BERT-phishing   & 97.9\% & 98.9\% & 93.6\% & 94.6\% & 95.7\% & 96.8\% & 89.4\% & 91.3\% \\
     DPR-ctx-encoder & 98.0\% & 98.0\% & 95.9\% & 97.9\% & 95.9\% & 96.9\% & 93.9\% & 96.8\% \\
    \midrule
    \multicolumn{9}{l}{\emph{CNN}}\\[-2pt]
     ResNet18        & 100.0\% & 100.0\% & 100.0\% & 100.0\% & 100.0\% & 100.0\% & 100.0\% & 100.0\% \\
     MNIST           & 100.0\% & 100.0\% & 100.0\% & 100.0\% & 96.0\% & 96.0\% & 100.0\% & 100.0\% \\
     MobileNet       & 100.0\% & 100.0\% & 100.0\% & 98.6\% & 100.0\% & 100.0\% & 99.0\% & 95.8\% \\
     VGG16           & 100.0\% & 100.0\% & 100.0\% & 100.0\% & 97.6\% & 98.8\% & 100.0\% & 100.0\% \\
     InceptionV3     & 100.0\% & 100.0\% & 100.0\% & 99.3\% & 100.0\% & 96.7\% & 100.0\% & 100.0\% \\
     EfficientNet    & 100.0\% & 100.0\% & 100.0\% & 100.0\% & 100.0\% & 100.0\% & 100.0\% & 98.0\% \\
     ShuffleNet      & 98.9\% & 99.5\% & 96.7\% & 98.3\% & 98.9\% & 99.5\% & 93.4\% & 85.4\% \\
     LeNet           & 100.0\% & 100.0\% & 100.0\% & 100.0\% & 100.0\% & 100.0\% & 100.0\% & 100.0\% \\
    \midrule
    \textbf{Average} & \textbf{99.2\%} & \textbf{99.4\%} & 98.0\% & 97.6\% & 98.1\% & 98.5\% & 96.8\% & 96.8\% \\
    \bottomrule
    \end{tabular*}

\vspace{2pt}
\parbox{\linewidth}{%
    \centering
    \footnotesize
    \textsuperscript{*} Since the baselines do not support Transformer
    models, we do not report a comparison for this stage.%
}
\vspace{-6mm}
\end{table}

\par
\noindent\textbf{Baselines.}
To the best of our knowledge, there are three tools that target end-to-end neural network decompilation: BTD \cite{btd}, DnD \cite{dnd}, and NeuroDeX~\cite{neurodex}. We use these three tools as baselines. 
NEUROSCOPE \cite{neuroscope} recovers CNN architectures, including operator types, attributes, and topology, but does not recover model weights.
These baselines primarily target small CNNs with static shapes and do not fully support Transformers, dynamic shapes, or complex operator fusion. To provide comprehensive coverage, we evaluate them on the union of the CNN models used in their original studies. We exclude methods that do not target end-to-end reconstruction of neural networks from binary executables.

\noindent\textbf{Experimental Environment.}
All experiments are conducted on a machine equipped with a 24-core Intel Core i9-13900 CPU and 64 GB of memory, running Ubuntu 20.04.6 LTS.

\subsection{Operator Type Recovery (RQ1)}

Table~\ref{tab:type} presents the operator type recovery results of four LLMs on the 18 models listed in Table~\ref{tab:models}. 
Since multiple fused operators can reuse the same kernel with different runtime parameter tensor values, 
we measure recovery accuracy by counting the number of primitive operators in each kernel, without considering the number of kernel invocations.

We evaluate LLM performance using recall ($R$) and F1 score ($F_1$). 
Precision ($P$), recall, and F1 score are defined as 
$P = \mathrm{TP}/(\mathrm{TP}+\mathrm{FP})$, 
$R = \mathrm{TP}/(\mathrm{TP}+\mathrm{FN})$, and 
$F_1 = 2\mathrm{TP}/(2\mathrm{TP}+\mathrm{FP}+\mathrm{FN})$, respectively. 
A true positive (TP) is a correctly identified primitive operator instance. 
A false positive (FP) is a predicted primitive operator instance without a corresponding ground-truth instance. 
A false negative (FN) is a ground-truth primitive operator instance missed by the prediction.


\noindent
\begin{minipage}[t]{0.45\columnwidth}

  \setlength{\parindent}{\normalparindent}

For each model, we aggregate primitive operator instances across all kernels and compute micro-averaged recall and F1 from the TP, FP, and FN counts.
 Overall, GPT-5.4 achieves the best performance, with recall and F1 scores of 99.2\% and 99.4\%, respectively. The corresponding scores are 98.0\% and 97.6\% for Kimi-k3, 98.1\% and 98.5\% for Claude-Opus-4.6, and 96.8\% and 96.8\% for Qwen3.7-Max.

Although GPT-5.4, the best-performing LLM in our evaluation, does not achieve perfect performance, DeFusion corrects all of its remaining type-inference errors through runtime-based patching and feedback-guided refinement. 

To assess the impact of LLM output variability on operator type recovery, we conducted three independent runs of GPT-5.4 using identical prompts and the same 18 models, as shown in Table~\ref{tab:type_gpt_runs}. 
The average recall scores across the three runs were 99.2\%, 98.8\%, and 98.9\%, respectively, while the corresponding average F1 scores were 99.4\%, 99.2\%, and 99.3\%. 

\end{minipage}
\hfill
\begin{minipage}[t]{0.53\columnwidth}

   \vspace{0pt}
    \centering
    \footnotesize

    \captionof{table}{
        Operator type recovery across three independent runs of GPT-5.4.
    }
    \label{tab:type_gpt_runs}

    \begin{adjustbox}{max width=\linewidth}
    \begin{tabular}{
        @{}
        l@{\hspace{8pt}}
        c@{\hspace{6pt}}c
        @{\hspace{10pt}}
        c@{\hspace{6pt}}c
        @{\hspace{10pt}}
        c@{\hspace{6pt}}c
        @{}
    }
        \toprule
        \multirow{2}{*}{Model}
        & \multicolumn{2}{c}{\scriptsize GPT-5.4 Run 1}
        & \multicolumn{2}{c}{\scriptsize GPT-5.4 Run 2}
        & \multicolumn{2}{c}{\scriptsize GPT-5.4 Run 3} \\ [-2pt]
        \cmidrule(lr){2-3}
        \cmidrule(lr){4-5}
        \cmidrule(lr){6-7}

        & Recall & F1
        & Recall & F1
        & Recall & F1 \\[-2pt]
        \midrule

        \multicolumn{7}{l}{\emph{Transformer / LLM}}\\ [-2pt]

        Qwen2-7B
        & 99.0\% & 99.5\%
        & 97.0\% & 98.0\%
        & 98.0\% & 98.5\% \\

        Llama-3.2-3B
        & 99.0\% & 99.5\%
        & 98.0\% & 99.0\%
        & 96.9\% & 97.9\% \\

        GPT-Neo-1.3B
        & 98.6\% & 99.3\%
        & 98.6\% & 99.3\%
        & 98.6\% & 99.3\% \\

        OPT-1.3B
        & 100.0\% & 100.0\%
        & 100.0\% & 100.0\%
        & 100.0\% & 100.0\% \\

        GPT-Neo-125M
        & 98.7\% & 99.4\%
        & 98.7\% & 99.4\%
        & 98.7\% & 99.4\% \\

        OPT-125M
        & 100.0\% & 100.0\%
        & 100.0\% & 100.0\%
        & 100.0\% & 100.0\% \\

        SPECTER
        & 98.0\% & 98.0\%
        & 98.0\% & 98.0\%
        & 98.0\% & 99.0\% \\

        TinyBERT
        & 98.0\% & 98.0\%
        & 98.0\% & 99.0\%
        & 98.0\% & 99.0\% \\

        BERT-phishing
        & 97.9\% & 98.9\%
        & 97.9\% & 97.9\%
        & 97.9\% & 96.8\% \\

        DPR-ctx-encoder
        & 98.0\% & 98.0\%
        & 98.0\% & 98.0\%
        & 98.0\% & 99.0\% \\

        \midrule
        \multicolumn{7}{l}{\emph{CNN}}\\

        ResNet18
        & 100.0\% & 100.0\%
        & 100.0\% & 100.0\%
        & 100.0\% & 100.0\% \\

        MNIST
        & 100.0\% & 100.0\%
        & 100.0\% & 100.0\%
        & 100.0\% & 100.0\% \\

        MobileNet
        & 100.0\% & 100.0\%
        & 100.0\% & 100.0\%
        & 100.0\% & 100.0\% \\

        VGG16
        & 100.0\% & 100.0\%
        & 100.0\% & 100.0\%
        & 100.0\% & 100.0\% \\

        InceptionV3
        & 100.0\% & 100.0\%
        & 100.0\% & 100.0\%
        & 100.0\% & 100.0\% \\

        EfficientNet
        & 100.0\% & 100.0\%
        & 100.0\% & 100.0\%
        & 100.0\% & 100.0\% \\

        ShuffleNet
        & 98.9\% & 99.5\%
        & 94.5\% & 97.2\%
        & 96.7\% & 98.3\% \\

        LeNet
        & 100.0\% & 100.0\%
        & 100.0\% & 100.0\%
        & 100.0\% & 100.0\% \\

        \midrule

        \textbf{Average}
        & \textbf{99.2\%} & \textbf{99.4\%}
        & 98.8\% & 99.2\%
        & 98.9\% & 99.3\% \\

        \bottomrule
        \end{tabular}
    \end{adjustbox}

\end{minipage}

\par\medskip

The consistent performance across runs demonstrates the stability of GPT-5.4 in operator type recovery.

Therefore, we have the following answer to RQ1:

\noindent\fbox{%
  \parbox{\dimexpr\linewidth\fboxsep\fboxrule\relax}{%
  \textbf{Answer to RQ1:} DeFusion can recover types of both fused and unfused operators across all evaluated CNNs, Transformers, and LLMs.
  }%
  }%

\begin{table}[t]
    \centering
    \footnotesize
    \setlength{\tabcolsep}{2.5pt}
    \renewcommand{\arraystretch}{1.12}
    \caption{Recovery and model decompilation results of our approach using GPT-5.4, together with previously reported model-decompilation results from prior systems.}
    \label{tab:attr}
\vspace{-2mm}
    \resizebox{\columnwidth}{!}{
    \begin{tabular}{l c c | c | c c c | c c c c}
    \toprule
    \multirow{2}{*}{Model} 
    & \multicolumn{2}{c|}{\tiny Type Recovery}
    & \multirow{2}{*}{\tiny \shortstack{Topology\\Recovery}}
    & \multicolumn{3}{c|}{\tiny Operator Metadata Recovery}
    & \multicolumn{4}{c}{\tiny Model Decompilation} \\[-2pt]
    
    \cmidrule(lr){2-3}
    \cmidrule(lr){5-7}
    \cmidrule(lr){8-11}

    & \tiny LLM
    & \tiny Patching
    &
    & \tiny LLM
    & \tiny Patching
    & \tiny Refinement-Loop
    & \tiny DeFusion
    & \tiny DnD
    & \tiny BTD
    & \tiny NeuroDeX \\ [-2pt]
    \midrule

    \multicolumn{11}{l}{\emph{Transformer / LLM}}\\[-2pt]
    Qwen2-7B    & 99.0\%  & 99.0\%*  &99.0\%* &  98.0\%  &100.0\% & 100.0\% & 100.0\% & N/S & N/S  & N/S \\
    Llama-3.2-3B    & 99.0\%  & 99.0\%* &99.0\%* &  98.0\% &100.0\% & 100.0\% & 100.0\% & N/S & N/S  & N/S \\
    GPT-Neo-1.3B    & 98.6\% & 100.0\% &100.0\% & 97.2\% & 100.0\% & 100.0\% & 100.0\% & N/S & N/S & N/S \\
    OPT-1.3B        & 100.0\% & 100.0\% & 100.0\% & 97.0\% & 100.0\% & 100.0\% & 100.0\% & N/S & N/S & N/S \\
    {\scriptsize GPT-Neo-125M}    & 98.7\% & 100.0\%& 100.0\%& 97.5\% & 100.0\%& 100.0\% & 100.0\% & N/S & N/S  & N/S \\
    OPT-125M        & 100.0\% & 100.0\% & 100.0\% & 97.5\% & 100.0\% & 100.0\% & 100.0\% & N/S & N/S  & N/S \\
  SPECTER  & 98.0\% & 100.0\%& 100.0\% & 93.9\%& 100.0\%& 100.0\% & 100.0\% & N/S & N/S  & N/S \\
    TinyBERT        & 98.0\% &100.0\% & 100.0\%& 94.0\% & 100.0\%& 100.0\% & 100.0\% & N/S & N/S & N/S \\
    BERT-phishing            & 97.9\% & 100.0\% & 100.0\% & 93.6\% & 100.0\% &100.0\%  & 100.0\% & N/S & N/S  & N/S \\
    {\scriptsize DPR-ctx-encoder} & 98.0\% & 100.0\% & 100.0\% & 93.9\% &100.0\% & 100.0\% & 100.0\% & N/S & N/S  & N/S \\
    \midrule
    \multicolumn{11}{l}{\emph{CNN}} \\[-2pt]
    ResNet18        & 100.0\% & 100.0\%  & 100.0\% & 100.0\% & 100.0\% &100.0\%  & 100.0\% & 100.0\% & 100.0\%  & 100.0\% \\
    MNIST           & 100.0\% & 100.0\%  &100.0\%&100.0\%& 100.0\% & 100.0\% & 100.0\% & 100.0\% & $\dagger$ & $\dagger$ \\
    MobileNet     & 100.0\% & 100.0\% & 100.0\%& 100.0\% &100.0\%  &100.0\%  & 100.0\% & 100.0\% & 100.0\%  & 100.0\% \\
    VGG16           & 100.0\% &100.0\%  & 100.0\%&100.0\% &100.0\%  &100.0\%  & 100.0\% & $\dagger$ & 100.0\%  & 100.0\% \\
    InceptionV3     & 100.0\% &100.0\% & 100.0\%& 95.9\% &95.9\% & 100.0\% & 100.0\% & $\dagger$ & 100.0\%  & 100.0\% \\
    EfficientNet & 100.0\% & 100.0\%  &100.0\% & 100.0\% &100.0\%  &100.0\%  & 100.0\% & $\dagger$ & 100.0\%  & 100.0\% \\
    ShuffleNet   & 98.9\% & 98.9\%*& 98.9\%*& 98.9\%& 98.9\% & 100.0\%& 100.0\% & $\dagger$ & 100.0\%  & 100.0\% \\
    LeNet   & 100.0\% &100.0\% & 100.0\%&100.0\%  & 100.0\% &100.0\%  & 100.0\% & $\dagger$ & $\dagger$ & $\dagger$ \\
    \bottomrule
    \end{tabular}}
    
    \parbox{\textwidth}{\footnotesize An asterisk (*) indicates that the error is corrected by the LLM during metadata recovery. 
    N/S indicates that the method does not support decompiling Transformer or LLM models. 
    Results for DeFusion are obtained in our evaluation. Results for prior systems are taken from the main evaluations in their original papers and follow their respective evaluation criteria. \(\dagger\) indicates that the corresponding model was not evaluated in the original paper. It does not imply lack of support.
}
\end{table}

\subsection{Operator Metadata Recovery (RQ2)}

This section further compares the capability of different approaches in recovering operator metadata. 
Table~\ref{tab:supported_attrs} summarizes the attributes and operand roles required to be recovered for different operators. 
A checkmark $\checkmark$ indicates that a method can fully recover all required attributes and operand roles of the corresponding operator. 
Operators that do not require additional attribute or operand role recovery are omitted from the table.

For operators such as \texttt{conv2d}, \texttt{pooling}, and \texttt{softmax}, both DeFusion and existing approaches can recover the metadata required for model reconstruction. 
However, existing approaches~\cite{btd,neuroscope,dnd,neurodex} cannot locate the computation boundaries of different primitive operators within fused operators. 
Consequently, they cannot recover intermediate primitive operators in fused operators.

DeFusion identifies primitive operators within fused operators and recovers their corresponding metadata. 
It supports metadata recovery for operators such as \texttt{layer\_norm}, \texttt{broadcast\_to}, \texttt{strided\_slice}, \texttt{scatter\_nd}, \texttt{where}, and \texttt{arange}.
Overall, DeFusion recovers the metadata of all fused operators in the evaluated models after the Refinement-Loop phase. 
The next subsection further reports the quantitative operator metadata recovery results on different models.
Thus, we have the following answer to RQ2.

\par
\vspace{2pt}
\noindent
\fbox{%
\parbox{0.95\linewidth}{%
\textbf{Answer to RQ2:} DeFusion recovers operator metadata for all 18 evaluated models, spanning CNNs, Transformers, and LLMs, even under complex operator fusion.
}%
}
\par

\subsection{End-to-End Model Decompilation (RQ3)} 
\label{sec:end-to-end}

Table~\ref{tab:attr} summarizes the recovery results at each stage of DeFusion and the final model decompilation results. Given our limited budget, we do not evaluate the complete recovery pipeline with every candidate LLM. We use GPT-5.4 in subsequent experiments, as it achieves the highest overall accuracy in Table~\ref{tab:type}.

\noindent
\begin{minipage}[t]{0.50\columnwidth}

 \vspace{0pt}

   \setlength{\parindent}{2em}
 Under \textbf{Type Recovery}, Columns 2 and 3 under \textbf{Type Recovery} report the accuracy of type recovery for primitive operators using the LLM alone (Sec.~\ref{sec:type}) and after patching (Sec.~\ref{sec:patch}), respectively.  \textbf{Topology Recovery} reports the accuracy of the topology reconstructed within fused operators. Under \textbf{Operator Metadata Recovery}, Columns 5--7 report the operator metadata recovery accuracy obtained using the LLM alone (Sec.~\ref{sec:attr}), after patching (Sec.~\ref{sec:patch}), and after the feedback-guided refinement loop, respectively (Sec.~\ref{sec:loop}). \textbf{Model Decompilation} reports the final end-to-end decompilation results using different tools.

   For Transformers and small LLMs, the initial operator type recovery accuracy ranges from 97.9\% to 100.0\%. After correcting the type of the \texttt{slice} operator through runtime patching, the accuracy reaches 100.0\% for all models except Qwen2-7B and Llama-3.2-3B. For these two models, type recovery misses one operator, and topology recovery reveals the resulting missing read and write relationships between operators. The missing operator is subsequently recovered by the LLM during metadata inference. The initial metadata recovery accuracy ranges from 93.6\% to 98.0\%. After correcting the metadata of the \texttt{take} operator through patching, the accuracy reaches 100.0\% for all models.

   For CNNs, most models achieve 100.0\% accuracy in type, topology, and metadata recovery. For ShuffleNet, type recovery misses one operator, and topology recovery reveals the resulting missing read and write relationships between operators. The missing operator is subsequently recovered by the LLM during metadata inference, but the output tensor order of the \texttt{split} operator is incorrectly inferred.
    During the refinement loop, DeFusion provides the LLM with test information, including the first 8 elements of each output tensor recorded during dynamic testing, to guide correction of the order of the inferred output tensors. For InceptionV3, the metadata of two convolution operators is initially recovered incorrectly but is corrected after one round of feedback-based refinement.

    \noindent\textbf{Model Decompilation.}
We assess behavioral equivalence by running the original binary and the decompiled model (via ONNX Runtime's CPU Execution Provider) in the same environment and comparing their outputs on identical inputs.

\end{minipage}\hfill%
\begin{minipage}[t]{0.47\columnwidth}

    \vspace{0pt}
    \centering
    \captionsetup{font=footnotesize,skip=3pt}

    \captionof{table}{Operator attributes and operand roles
    supported by each method. Operators that require no
    specialized attributes are omitted.}
    \label{tab:supported_attrs}

    \tiny
    \setlength{\tabcolsep}{0.2pt}
    \renewcommand{\arraystretch}{1.2}
    \setlength{\extrarowheight}{0pt}
    \setlength{\aboverulesep}{0.3ex}
    \setlength{\belowrulesep}{0.2ex}

    \adjustbox{max width=\linewidth}{%
    \begin{tabular}{@{}
        >{\raggedright\arraybackslash}m{0.23\linewidth}
        >{\raggedright\arraybackslash}p{0.26\linewidth}
        >{\raggedright\arraybackslash}p{0.23\linewidth}
        *{5}{c}
    @{}}
    \arrayrulecolor{black}
    \toprule
    Operator & Attributes & Operand roles
    & \rotatebox{55}{DND}
    & \rotatebox{55}{BTD}
    & \rotatebox{55}{NEUROSCOPE}
    & \rotatebox{55}{NeuroDeX}
    & \rotatebox{55}{Ours} \\
    \midrule
    \arrayrulecolor{gray}

\opname{conv2d} &
Kernel size\newline
Padding size\newline
Stride size &
Input tensor\newline
Weight tensor & $\checkmark$ & $\checkmark$ & $\checkmark$ & $\checkmark$ & $\checkmark$ \\
\arrayrulecolor{gray}\specialrule{0.2pt}{0pt}{0pt}
\opname{avg\_pool2d} &
Kernel size\newline
Padding size\newline
Stride size & & $\checkmark$ & $\checkmark$ & $\checkmark$ & $\checkmark$ & $\checkmark$ \\
\arrayrulecolor{gray}\specialrule{0.2pt}{0pt}{0pt}
\opname{max\_pool2d} &
Kernel size\newline
Padding size\newline
Stride size &
 & $\checkmark$ & $\checkmark$ & $\checkmark$ & $\checkmark$ & $\checkmark$ \\
\arrayrulecolor{gray}\specialrule{0.2pt}{0pt}{0pt}
\opname{transpose} &
Dimension permutation & & $\checkmark$ & $\checkmark$ &$\checkmark$ & $\checkmark$ & $\checkmark$ \\
\arrayrulecolor{gray}\specialrule{0.2pt}{0pt}{0pt}
\opname{matmul} &
Transpose first operand\newline
Transpose second operand &
& $\checkmark$ & $\checkmark$ & $\checkmark$  & $\checkmark$ & $\checkmark$ \\
\arrayrulecolor{gray}\specialrule{0.2pt}{0pt}{0pt}
\opname{softmax} &
Normalization axis & & $\checkmark$  & $\checkmark$  & $\checkmark$  & $\checkmark$ & $\checkmark$ \\
\arrayrulecolor{gray}\specialrule{0.2pt}{0pt}{0pt}
\opname{concat} &
Concatenation axis &
Input tensor list & $\checkmark$ & $\checkmark$ & $\checkmark$& $\checkmark$ & $\checkmark$ \\
\arrayrulecolor{gray}\specialrule{0.2pt}{0pt}{0pt}
\opname{reshape} & -- &
Input tensor\newline
Target shape & $\checkmark$
& $\checkmark$ & & $\checkmark$ & $\checkmark$ \\
\arrayrulecolor{gray}\specialrule{0.2pt}{0pt}{0pt}
\opname{expand\_dims} & -- &
Input tensor\newline
Inserted axes & $\checkmark$ & $\checkmark$ & & $\checkmark$ & $\checkmark$ \\
\arrayrulecolor{gray}\specialrule{0.2pt}{0pt}{0pt}
\opname{mean} &
Reduction axes & & $\checkmark$ & $\checkmark$ & & $\checkmark$ & $\checkmark$ \\
\arrayrulecolor{gray}\specialrule{0.2pt}{0pt}{0pt}
\opname{batch\_norm} &
epsilon\newline
momentum &
Input tensor\newline
Scale, 
Bias,
Mean,\newline
Variance & $\checkmark$ & $\checkmark$ & & $\checkmark$ & $\checkmark$ \\
\arrayrulecolor{gray}\specialrule{0.2pt}{0pt}{0pt}
\opname{split} &
Split axis\newline
Number of outputs &
Input tensor\newline
Split count or sizes &  & $\checkmark$ & & $\checkmark$ & $\checkmark$ \\
\arrayrulecolor{gray}\specialrule{0.2pt}{0pt}{0pt}
\opname{clip} & -- &
Input tensor\newline
Lower bound\newline
Upper bound &  & $\checkmark$ & & $\checkmark$ & $\checkmark$ \\
\arrayrulecolor{gray}\specialrule{0.2pt}{0pt}{0pt}
\opname{divide} & -- &
Dividend\newline
Divisor & & & &$\checkmark$ & $\checkmark$ \\
\arrayrulecolor{gray}\specialrule{0.2pt}{0pt}{0pt}
\opname{power} & -- &
Base\newline
Exponent & & & &$\checkmark$ & $\checkmark$ \\
\arrayrulecolor{gray}\specialrule{0.2pt}{0pt}{0pt}
\opname{layer\_norm} &
First normalized axis\newline
Numerical stability constant &
Input tensor\newline
Scale\newline
Bias & & & & & $\checkmark$ \\
\arrayrulecolor{gray}\specialrule{0.2pt}{0pt}{0pt}
\opname{subtract} & -- &
Minuend\newline
Subtrahend & & & & & $\checkmark$ \\
\arrayrulecolor{gray}\specialrule{0.2pt}{0pt}{0pt}
\opname{broadcast\_to} & -- &
Input tensor\newline
Target shape & & & & & $\checkmark$ \\
\arrayrulecolor{gray}\specialrule{0.2pt}{0pt}{0pt}
\opname{strided\_slice} & -- &
Input tensor\newline
Start indices\newline
Exclusive end indices\newline
Sliced axes\newline
Slice strides & & & & & $\checkmark$ \\
\arrayrulecolor{gray}\specialrule{0.2pt}{0pt}{0pt}
\opname{take} &
Gather axis &
Source tensor\newline
Index tensor & & & & & $\checkmark$ \\
\arrayrulecolor{gray}\specialrule{0.2pt}{0pt}{0pt}
\opname{scatter\_nd} &
Update reduction &
Base tensor\newline
Update indices\newline
Update values & & & & & $\checkmark$ \\
\arrayrulecolor{gray}\specialrule{0.2pt}{0pt}{0pt}
\opname{where} & -- &
Selection mask\newline
True branch values\newline
False branch values & & & & & $\checkmark$ \\
\arrayrulecolor{gray}\specialrule{0.2pt}{0pt}{0pt}
\opname{triu} &
Upper triangle selection &
Input tensor\newline
Diagonal offset & & & & & $\checkmark$ \\
\arrayrulecolor{gray}\specialrule{0.2pt}{0pt}{0pt}
\opname{arange} & -- &
Inclusive start\newline
Exclusive limit\newline
Step size & & & & & $\checkmark$ \\
\arrayrulecolor{gray}\specialrule{0.2pt}{0pt}{0pt}
\opname{cast} &
Rounding mode\newline
Out-of-range saturation\newline
Target data type &
Input tensor & & & & & $\checkmark$ \\
\arrayrulecolor{gray}\specialrule{0.2pt}{0pt}{0pt}
\opname{equal} & -- &
Left operand\newline
Right operand & & & & & $\checkmark$ \\
\arrayrulecolor{gray}\specialrule{0.2pt}{0pt}{0pt}
\opname{greater} & -- &
Left operand\newline
Right operand & & & & & $\checkmark$ \\
\arrayrulecolor{gray}\specialrule{0.2pt}{0pt}{0pt}
    \arrayrulecolor{black}
    \bottomrule
    \end{tabular}%
    }

\end{minipage}

\par\medskip

For CNN models, we use the publicly released validation set of BTD, consisting of 100 randomly selected images from ImageNet~\cite{deng2009imagenet} . BTD compares the predicted labels and confidence scores produced for each input. If the predicted labels match and the confidence scores are identical or differ only by negligible floating-point errors, the outputs are considered behaviorally equivalent. We use the same validation procedure.

For Transformer models, we randomly select 100 inputs of varying lengths from the public WikiText-103~\cite{wikitext103} validation set. These inputs are included in the released experimental artifacts. We use different comparison methods depending on the model output type. For classification models, we compare predicted labels and scores. For decoders, we compare predicted tokens and corresponding logits at each position. For encoders without classification heads, we use relative $L_2$ error and cosine similarity to assess the consistency of output feature representations. We consider the outputs equivalent if they match or differ only by negligible floating-point errors, as determined by the corresponding comparison metrics.


We first manually inspect the decompiled models to assess their equivalence, and then validate them using the aforementioned method with a mean error threshold of $10^{-3}$. All models reconstructed by DeFusion pass validation on all validation inputs.
The rightmost columns compare the model decompilation capabilities of prior tools.
 \textbf{N/S} indicates that a tool does not support Transformer or LLM decompilation. These tools cannot recover primitive operator types, topologies, or metadata within fused operators without fixed fusion patterns.

\textbf{Decompiled Models and Fused Operators}.
Table \ref{tab:fusion-patterns} shows all the decompiled fused operators by DeFusion in the experiments. Note that the capabilities of our tool are not limited to these fused patterns. Fig 2 in the Appendix shows a part of the decompiled computation graph of GPT-Neo-125M. More results are provided in our artifacts.

Overall, we have the following answer to RQ3:

\noindent\fbox{%
\parbox{\dimexpr\linewidth\fboxsep\fboxrule\relax}{%
\textbf{Answer to RQ3:} DeFusion successfully performs end-to-end decompilation of neural network binaries across all 18 evaluated models, including CNNs, Transformers, and LLMs with more than seven billion parameters.
}%
}

\subsection{Randomly Generated and Manually Constructed Models.}
To evaluate whether DeFusion can recover network structures beyond existing model libraries, we tested a randomly generated model and a manually constructed model. Table~\ref{tab:random-model} presents the results.

The random model was generated using NNSmith~\cite{liu2023nnsmith}, a tool that generates diverse and valid random computation graphs for testing deep learning compilers. The test model contains 23 distinct operators and has a randomly generated topology. The types of each operator's successors are determined by the random graph generation process rather than by a predefined model architecture (see Fig. 1 in the appendix).
 During the refinement loop, DeFusion used runtime errors from dynamic testing to guide further LLM reasoning and correct an operator type prediction error. As a result, DeFusion recovered the type information, topology, and operator metadata, and successfully decompiled the model.
 We also manually designed a network that is absent from existing model libraries. DeFusion correctly decompiled this model as well. Both test models are included in our artifact. 

 These results provide further evidence that DeFusion generalizes to unknown network structures. Beyond common models such as CNNs and LLMs, it successfully decompiled the randomly generated and manually constructed networks in our evaluation.


\begin{table}[t]
    \centering
    \footnotesize
    \setlength{\tabcolsep}{8pt}
    \renewcommand{\arraystretch}{1.15}

    \caption{Recovery results of our approach on randomly generated and handcrafted models.}
    \label{tab:random-model}

    \resizebox{\textwidth}{!}{
    \begin{tabular}{l c c | c | c c c}
    \toprule

    \multirow{2}{*}{Model}
    & \multicolumn{2}{c|}{Type Recovery}
    & \multirow{2}{*}{\shortstack{Topology\\Recovery}}
    & \multicolumn{3}{c}{Metadata Recovery} \\

    \cmidrule(lr){2-3}
    \cmidrule(lr){5-7}

    & LLM
    & Patching
    &
    & LLM
    & Patching
    & Refinement-Loop \\

    \midrule

    Random Model
    & 97.1\% & 97.1\% & 100.0\%
    & 97.1\% & 97.1\% & 100.0\% \\

    Handcrafted Model
    & 100.0\% & 100.0\% & 100.0\%
    & 100.0\% & 100.0\% & 100.0\% \\

    \bottomrule
    \end{tabular}
    }
\end{table}

\begin{table*}[t]
  \centering
  \tiny
  \setlength{\tabcolsep}{4pt}
  \renewcommand{\arraystretch}{1.05}
  \caption{Fusion patterns supported by the baseline tools, as well as the fusion patterns decompiled by our tool in the experiments. Note that the capabilities of our tool are not limited to these observed fusion patterns.}
  \label{tab:fusion-patterns}

  \begin{tabular}{@{}l m{0.78\textwidth}@{}}
    \toprule
    Method & Fusion patterns \\
    \midrule

    BTD &
  \shortstack[l]{%
    \texttt{conv2d relu add}\\[-1pt]
    \texttt{conv2d add}\\[-1pt]
    \texttt{conv2d reshape add clip}\\[-1pt]
    \texttt{conv2d add clip}\\[-1pt]
    \texttt{conv2d reshape add}\\[-1pt]
    \texttt{dense add pack}\\[-1pt]
    \texttt{concatenate reshape split}\\[-1pt]
    \texttt{concatenate reshape}\\[-1pt]
    \texttt{relu dense add pack}%
  } \\[-1pt]

    \midrule

    NEUROSCOPE &
\texttt{conv2d add} \\[-1pt]

    \midrule

NeuroDeX &
\shortstack[l]{%
  \texttt{conv2d .(mul/add)*(activation)?}\\[-1pt]
  \texttt{dense.(mul/add)*.(activation)?}\\[-1pt]
  \texttt{add .(activation)?}\\[-1pt]
  \texttt{concat.(reshape \textperiodcentered transpose .reshape)?.(activation)?}\\[-1pt]
  \texttt{concat(reshape .transpose .reshape)?.split}\\[-1pt]
  \texttt{reshape .transpose.reshape.}%
} \\[-1pt]

\midrule

\begin{tabular}[c]{@{}l@{}}
  Fused Operators\\[-1pt]
  decompiled by DeFusion
\end{tabular}
&
\begin{minipage}[c]{\linewidth}
  \raggedright
  \setlength{\baselineskip}{7pt}
  \texttt{strided\_slice, matmul, where, add}\\[-1pt]
  \texttt{matmul, add}\\[-1pt]
  \texttt{transpose, cast, transpose}\\[-1pt]
  \texttt{conv2d, add}\\[-1pt]
  \texttt{conv2d, add, tir\_sigmoid, multiply}\\[-1pt]
  \texttt{expand\_dims, expand\_dims, broadcast\_to, cast, subtract, cast, cast, where}\\[-1pt]
  \texttt{transpose, concatenate}\\[-1pt]
  \texttt{transpose, strided\_slice, tir\_negative, strided\_slice, concatenate, multiply, multiply, add, expand\_dims, broadcast\_to}\\[-1pt]
  \texttt{matmul, tir\_sigmoid, multiply, multiply}\\[-1pt]
  \texttt{expand\_dims, cast, cast}\\[-1pt]
  \texttt{concatenate, divide}\\[-1pt]
  \texttt{tir\_abs, cast}\\[-1pt]
  \texttt{matmul, divide, add}\\[-1pt]
  \texttt{mean, add, tir\_sqrt, divide, multiply, add}\\[-1pt]
  \texttt{matmul, add, tir\_tanh}\\[-1pt]
  \texttt{softmax, cast}\\[-1pt]
  \texttt{arange, expand\_dims, expand\_dims, expand\_dims, reshape, cast, multiply, add}\\[-1pt]
  \texttt{expand\_dims, expand\_dims, cast, strided\_slice, cast, add, equal, cast, strided\_slice, where}\\[-1pt]
  \texttt{tir\_cos, relu, strided\_slice}\\[-1pt]
  \texttt{arange, strided\_slice, broadcast\_to, broadcast\_to, broadcast\_to, broadcast\_to, expand\_dims, expand\_dims, expand\_dims, expand\_dims, concatenate}\\[-1pt]
  \texttt{matmul, add, relu}\\[-1pt]
  \texttt{concatenate, transpose}\\[-1pt]
  \texttt{relu, concatenate, reshape, transpose, reshape}\\[-1pt]
  \texttt{expand\_dims, expand\_dims, cast, subtract, multiply}\\[-1pt]
  \texttt{transpose, strided\_slice, tir\_negative, strided\_slice, concatenate, multiply, multiply, add, multiply}\\[-1pt]
  \texttt{matmul, add, add}\\[-1pt]
  \texttt{add, add}\\[-1pt]
  \texttt{tir\_sin, multiply, multiply, expand\_dims}\\[-1pt]
  \texttt{matmul, add, cast}\\[-1pt]
  \texttt{tir\_sin, tir\_sigmoid}\\[-1pt]
  \texttt{conv2d, add, tir\_tanh}\\[-1pt]
  \texttt{matmul, add, power, multiply, add, multiply, tir\_tanh, multiply, add, multiply}\\[-1pt]
  \texttt{mean, subtract}\\[-1pt]
  \texttt{matmul, add, divide, erf, add, multiply, multiply}\\[-1pt]
  \texttt{conv2d, add, add}\\[-1pt]
  \texttt{maximum, minimum, multiply}\\[-1pt]
  \texttt{relu, relu, concatenate, reshape, transpose, reshape, split}\\[-1pt]
  \texttt{matmul, strided\_slice, add}\\[-1pt]
  \texttt{transpose, cast}\\[-1pt]
  \texttt{conv2d, add, add, relu}\\[-1pt]
  \texttt{strided\_slice, strided\_slice, matmul, where, strided\_slice, add}\\[-1pt]
  \texttt{transpose, multiply}\\[-1pt]
  \texttt{arange, expand\_dims, expand\_dims, expand\_dims, less\_equal, cast, cast, cast, logical\_and}\\[-1pt]
  \texttt{matmul, add, multiply}\\[-1pt]
  \texttt{mean, add, tir\_sqrt, divide, multiply, cast, multiply}\\[-1pt]
  \texttt{broadcast\_to, arange, greater, triu, cast, multiply, expand\_dims, expand\_dims, broadcast\_to}\\[-1pt]
  \texttt{maximum, minimum}\\[-1pt]
  \texttt{softmax, not\_equal, where}\\[-1pt]
  \texttt{broadcast\_to, cast, cast}\\[-1pt]
  \texttt{transpose, expand\_dims, broadcast\_to}\\[-1pt]
  \texttt{cast, cast, logical\_and}\\[-1pt]
  \texttt{conv2d, add, maximum, minimum}\\[-1pt]
  \texttt{conv2d, add, relu}\\[-1pt]
  \texttt{conv2d, add, tir\_sigmoid, multiply, add}\\[-1pt]
  \texttt{tir\_cos, multiply, multiply, expand\_dims}\\[-1pt]
  \texttt{arange, expand\_dims, expand\_dims, expand\_dims}\\[-1pt]
  \texttt{cast, add}\\[-1pt]
  \texttt{relu, concatenate, reshape, transpose, reshape, split}\\
\end{minipage}
\\[-1pt]
\midrule
  \end{tabular}
\end{table*}

\section{Related Work}
\label{sec:related}
\textbf{Neural Network Binary Decompilation.}
Neural network binary decompilation has attracted increasing attention from the research community in recent years.
DnD~\cite{dnd} uses pattern matching to identify operator types and then combines symbolic execution with loop analysis to decompile neural network binaries. BTD~\cite{btd} uses an LSTM to identify operator types and performs symbolic execution to recover operator metadata. NeuroScope~\cite{neuroscope} does not decompile the computation graph from binaries directly. It infers operator types and metadata from sequences of runtime input and output tensors with neural networks. NeuroDeX~\cite{neurodex} handles operator fusion using operator-specific rules, such as identifying Conv–Add fusion based on function argument structures. Consequently, it supports only a limited set of fusion patterns commonly found in conventional CNNs. It lacks a general mechanism for identifying primitive operator instances within complex fused operators and reconstructing their internal dependencies, and thus cannot support the more diverse fusion patterns found in Transformers and LLMs.
 These tools~\cite{dnd,btd,neuroscope,neurodex} only support a fixed set of fusion patterns and cannot generalize to the complex and diverse operator fusion found in Transformers and LLMs.

Other tools target one or more phases in neural network decompilation.
NNReverse~\cite{chen2022learning} identifies operator types by encoding assembly instructions and control-flow information. 
REDLC~\cite{redlc} vectorizes assembly instructions and classifies operators using a Bi-LSTM and an MLP. NNReverse~\cite{chen2022learning} and REDLC~\cite{redlc} focus on operator type identification and do not recover network topology or weights from binary instructions. As their objectives differ from neural network binary decompilation and neither supports Transformers or LLMs, we exclude them from our comparison.

\textbf{Side-Channel Attacks on DNNs.}
Prior work has also exploited hardware side channels to extract model information.
CSINN~\cite{csinn} exploits timing and electromagnetic side-channel leakage to recover neural-network information. Hermes Attack~\cite{hermes} exploits PCIe traffic to recover DNN parameters and related model information. DeepTheft~\cite{deeptheft} leverages RAPL power side channels and learning-based inference to recover DNN topology and layer-wise hyperparameters. ~\cite{sidechannel} combines schematic analysis and electromagnetic side channels to reverse-engineer FPGA-based DNN accelerators.

\section{Conclusion}

We present DeFusion, a neural-network binary decompilation framework that integrates the semantic reasoning capabilities of large language models with static and dynamic program analysis. To our knowledge, DeFusion is the first decompilation system to support Transformers and LLMs.

Our evaluation demonstrates that DeFusion successfully decompiles all 18 evaluated models, spanning CNNs, Transformers, and LLMs, including models with more than seven billion parameters. By recovering high-level model information from optimized binaries, DeFusion enables white-box security analysis of deployed neural networks. Future work will extend DeFusion to binaries generated by additional AI compilers and targeting other hardware platforms.

 \section{Discussion}

Further discussions on binary platforms, memory overhead, and AI compilers are provided in the Appendix.



\bibliographystyle{ACM-Reference-Format}
\bibliography{paper}








\end{document}